%% file: main.tex
\DocumentMetadata{}

\documentclass[sigconf]{acmart}

\usepackage{makecell}
\usepackage{xspace}
\usepackage{algorithm}
\usepackage{tikz}
\usepackage{eso-pic}
\usepackage{algpseudocode}
\usepackage{amsmath}
\usepackage{subcaption}
\usepackage{algorithm,algpseudocode}
\usepackage{listings}
\definecolor{codegreen}{rgb}{0,0.6,0}
\definecolor{codegray}{rgb}{0.5,0.5,0.5}
\definecolor{codepurple}{rgb}{0.58,0,0.82}
\definecolor{backcolour}{rgb}{0.95,0.95,0.95}
\lstdefinestyle{mystyle}{
    backgroundcolor=\color{backcolour},   
    commentstyle=\color{codepurple},
    keywordstyle=\color{NavyBlue},
    numberstyle=\tiny\color{codegray},
    stringstyle=\color{codepurple},
    basicstyle=\ttfamily\tiny,
    breakatwhitespace=true,         
    breaklines=true,                 
    captionpos=t,                    
    keepspaces=false,                 
    numbers=left,                    
    numbersep=5pt,                  
    showspaces=false,                
    showstringspaces=false,
    showtabs=false,                  
    tabsize=2
}

\newcommand{\red}[1]{\textcolor{red}{#1}}

\newcommand{\method}{CoGraph\xspace}
\newcommand{\methodnospace}{CoGraph}
\newcommand{\chat}{Manual Chat\xspace}
\newcommand{\EAonly}{AutoGraph\xspace}

\newcommand{\friedman}[4]{{\small $\chi^{2}(#1)=#2$, $p #3 #4$}}
\newcommand{\wilcoxon}[2]{{\small $W=#1$, $p #2$}}

\definecolor{bcolor1}{rgb}     {1.0,0.0,0.0}
\definecolor{darkgreen}{rgb}     {0.0,0.5,0.0}
\definecolor{blue}{rgb}     {0,0.0,1.0}

\definecolor{red}{rgb}{1, 0, 0}
\definecolor{black}{rgb}{0, 0, 0}
\definecolor{blue}{rgb}{0, 0, 1}

\algnewcommand{\Inputs}[1]{%
  \State \textbf{Inputs:}
  \Statex \hspace*{\algorithmicindent}\parbox[t]{.8\linewidth}{\raggedright #1}
}
\algnewcommand{\Outputs}[1]{%
  \State \textbf{Outputs:}
  \Statex \hspace*{\algorithmicindent}\parbox[t]{.8\linewidth}{\raggedright #1}
}
\algnewcommand{\Initialize}[1]{%
  \State \textbf{Initialize:}
  \Statex \hspace*{\algorithmicindent}\parbox[t]{.8\linewidth}{\raggedright #1}
}

\AtBeginDocument{%
  \providecommand\BibTeX{{%
    \normalfont B\kern-0.5em{\scshape i\kern-0.25em b}\kern-0.8em\TeX}}}

\setcopyright{acmcopyright}
\copyrightyear{2026}
\acmYear{2026}
\acmDOI{XXXXXXX.XXXXXXX}

\begin{document}

\title[Human-LLM Co-Optimization of Graph-Structured Prompts for Generative Design]{Human-LLM Co-Optimization of \\ Graph-Structured Prompts for Generative Design}

\author{Jingjing Qiu}
\affiliation{%
  \institution{Department of Information Technology and Electrical Engineering}
  \institution{ETH Zürich}
  \country{Zurich, Switzerland}  
}
\email{jinqiu@ethz.ch}

\author{Yi-Chi Liao}
\affiliation{%
  \institution{Department of Computer Science}
  \institution{ETH Zürich}
  \country{Zurich, Switzerland}  
}
\affiliation{%
  \institution{Department of Computer Science and Information Engineering}
  \institution{National Taiwan University}
  \country{Taipei, Taiwan}  
}
\email{yichi@ntu.edu.tw}

\author{Christian Holz}
\affiliation{%
  \institution{Department of Computer Science}
  \institution{ETH Zürich}
  \country{Zurich, Switzerland}  
}
\email{christian.holz@inf.ethz.ch}

\renewcommand{\shortauthors}{Qiu et al.}

\begin{abstract}
\input{tex/0-abstract.tex}
\end{abstract}




\begin{teaserfigure}
    \centering%
    \includegraphics[width=\linewidth]{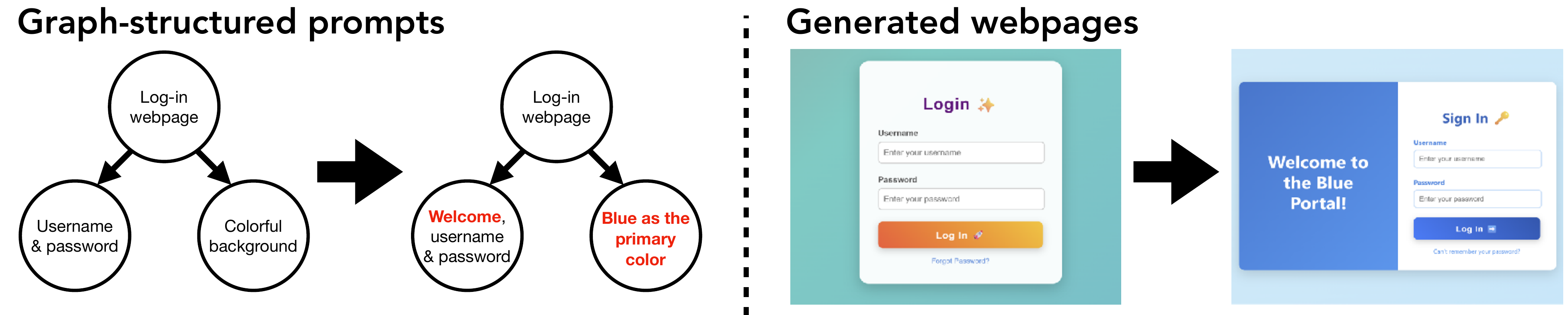}%
    \caption{
        Concept of Graph-of-Thoughts (GoT) with HTML webpage generation as an example. GoT is a structured form of prompt that decomposes a high-level goal (e.g., ``generate a log-in webpage'') into modular sub-prompts such as content and visual style. The GoT is an input for a target generative model to create a corresponding outcome. As the GoT optimizes across iterations (left), the generated webpages progressively improve in structure and alignment with the intended design (right).
    }
    \label{fig:teaser}
    \Description{Two graph-structured prompts illustrate the decomposition of a login webpage into interconnected design decisions. Changes to individual nodes correspond to changes in the generated webpages, including their layout, content, and color scheme.}
\end{teaserfigure}


\maketitle

\input{tex/1-introduction}

\input{tex/2-related_work}

\input{tex/3-implementation}

\input{tex/4-evaluation}

\input{tex/5-results}

\input{tex/7-discussion}

\input{tex/8-conclusion}

\begin{acks}
We thank Zhipeng Li for his insightful discussions throughout the project. Yi-Chi Liao was supported by the ETH Zurich Postdoctoral Fellowship Programme and the Yushan Fellow Program by the Ministry of Education (MOE), Taiwan (MOE-115-YSFEE-0003-007-P1).

\end{acks}

\bibliographystyle{ACM-Reference-Format}
\bibliography{sample-base}
\appendix

\clearpage
\input{tex/x_appendix.tex}
\end{document}

%% file: tex/0-abstract.tex
Prompts are the primary interface to steer generative models, yet crafting effective ones is difficult, especially for complex tasks like webpage design or creative writing that involve multiple interdependent components. Structured prompts decompose such tasks into modular sub-prompts, offering finer control and higher interpretability. Among different structures, Graph-of-Thoughts (GoT) represents prompts as graphs of interconnected sub-goals, but creating and refining GoTs is labor-intensive and poorly supported by automation. We introduce CoGraph, a human-LLM co-optimization framework for evolving GoT prompts. CoGraph combines human edits with LLM-driven variation in an evolutionary process, enabling the generated outcomes to progressively align with the implicit goals. Implemented as an interactive canvas, CoGraph supports iterative co-creation across diverse generative tasks. A user study on webpage generation shows that CoGraph helps participants reach satisfactory outcomes in fewer iterations and better supports them in exploring alternatives and expressing their design intent compared to manual prompting and preference-based optimization. We further show the applicability of CoGraph to broader image and video generation.

%% file: tex/1-introduction.tex
\section{Introduction}

Generative models shape everyday creative work, from writing \cite{imran2023analyzing, zhang2024systematic}, brainstorming \cite{chang2025framework}, and coding \cite{wan2024automatically} to visual design \cite{yang2023paint} and other contents \cite{singer2022make, cao2024dreamavatar, yang2023diffsound}, yet their usefulness still depends on a simple yet critical element: the prompt.
Crafting an effective prompt is difficult.
For humans, fully specifying the details needed for the desired output requires extensive effort.
Furthermore, generative models are black-boxes: the prompt that produces the optimal result is rarely obvious, and small word-level changes can lead to dramatically different results.
These challenges become even more severe for tasks that are inherently structured and composed of multiple interlinked parts.
For example, webpage design involves multiple components (e.g., header, body, footer, visual style, layout) that must be described with its own details but also in relation to one another.
Encoding such complexity into a flat prompt makes it difficult for humans to construct in detail, and also hard for the model to interpret and execute reliably.

Structural prompting strategies address this challenge by decomposing a large, multi-part task into explicit subproblems, enabling finer-grained control and targeted refinement.
Notable examples include Chain-of-Thoughts \cite{wei2022chain}, Tree-of-Thoughts \cite{yao2023tree}, and Graph-of-Thoughts (GoT) \cite{besta2024graph}.
These strategies break a large prompt into smaller sub-prompts and connect them through dependencies to guide reasoning and generation.
Within these topologies (e.g., chain, tree, or graph), each node specifies a distinct instruction or constraint of the generation goal, while edges capture semantic or logical relationships such as ordering, hierarchy, or conditionals.
Prior work has shown that structured prompts offer finer-grained control and improve performance \cite{wu2022ai, wu2022promptchainer, yao2024chainofthoughteffectivegraphofthoughtreasoning, wen2023mindmap}.
GoT is the most general and flexible topology, representing interconnected sub-prompts as an arbitrary graph (\autoref{fig:teaser}). 
Compared to Chain-of-Thoughts or Tree-of-Thoughts, GoT allows for convergence of thoughts and iterative revisiting through loops, thus offering the highest flexibility.

Despite these advantages, creating effective GoTs for \emph{real-world, generative design tasks} remains challenging. 
Consider, for example, generating HTML for a webpage: a GoT might require at least multiple nodes, each specifying different components or aspects of the design, such as the header, body, footer, visual style, and layout. 
Current GoT is automatically constructed via predefined policies and objective functions.
However, such assumptions rarely hold in real-world, open-ended design challenges, where goals are subjective, user-dependent, and cannot be reliably specified as explicit scoring functions.
Manual construction is also impractical. Unlike a single prompt, a GoT requires users to reason about both the global graph structure and the content of individual nodes, making the process labor-intensive and difficult to scale to complex tasks.
Finally, various interfaces and tools have been proposed to support prompt exploration and editing (e.g., comparing alternatives or refining prompts interactively \cite{guo2024prompthis,arawjo2024chainforge,mishra2023promptaid,joshi2025coprompter,brade2023promptify}). 
While these approaches help users analyze outputs and refine prompts, they are designed for typical, flat prompts and do not extend to structured representations like GoTs. 
Moreover, they still rely on users to construct and edit prompts manually, which remains challenging for complex, multi-component GoTs.
This gap motivates the question:
\emph{How can we effectively integrate human guidance and automated exploration to co-create and refine structured prompts for complex design tasks?}

We introduce a novel framework in which both the human user and LLM-based optimizer jointly compose and evolve GoTs for complex, open-ended tasks. 
We refer to this framework as \emph{Human-LLM \underline{Graph}-of-Thoughts \underline{Co}-Optimization} (\methodnospace).
\method combines a graph-structured prompt representation with an interactive optimization loop in which the user and an LLM-based optimizer act as co-designers.
The process begins with the user providing an initial prompt, which the LLM interprets to infer the user’s intent and decomposes into a batch of candidate GoTs.
Because users rarely specify all relevant details at once, the LLM automatically creates multiple nodes in the graph structure and determines the contents to form the initial GoT. 
It then diversifies into multiple GoTs; each GoT is then passed through the target generative model to produce corresponding outputs.
In each iteration, the user selects a preferred output, prompting the system to generate new GoT variations through mutation and crossover, applied to both the graph structure and the content of individual nodes.
The user can optionally edit the selected GoT to refine structure, adjust details, or reflect evolving goals as new ideas emerge.
Together, this process enables the iterative co-optimization of structure and content, balancing human steering with algorithmic exploration.

Importantly, \method is designed to be applicable across diverse generative tasks.
We implement a GoT Canvas Interface for users and LLMs to co-create GoTs.
In our user study on webpage replication, participants collaborated with LLMs under three conditions: (1) our \methodnospace, (2) manual prompt editing, and (3) automatic GoT optimization driven only by human selections but no manual editing.
Participants using our \method reached satisfactory outcomes in fewer iterations, achieved higher mean visual fidelity, and reported better subjective support for exploring alternatives and expressing their design intent.
The interaction analysis and participant feedback further highlight the benefits of localized refinement, preservation of manual decisions, and human guidance alongside automated exploration.
Beyond webpage design, we demonstrate the applicability of \method to image and video generation through two additional use cases.

In summary, this work makes two contributions:

\begin{enumerate}
    \item \textbf{A human–AI co-optimization framework}: 
    We introduce \methodnospace, a co-optimization framework in which humans and an LLM iteratively refine graph-structured prompts, enabling both efficient exploration and fine-grained control.

    \item \textbf{Empirical evaluation and demonstrated applicability:}
    Our study on web generation shows that \method reduces the number of iterations and better supports participants compared to the baselines.
    Additional use cases in image and video generation show the broader applicability of our approach.
\end{enumerate}

%% file: tex/2-related_work.tex
\section{Related work}
\label{sec:related_work}

\subsection{Generative Design and Prompting Strategies}

Large Language Models (LLMs) \cite{hadi2023survey, naveed2023comprehensive} are trained are widely applied to writing assistance \cite{imran2023analyzing, zhang2024systematic, fitria2023artificial, xiao2023enhancing, chang2025framework, franceschelli2024creativity, gomez2023confederacy, tian2024large, zhong2024let}.
Creative writing is a common use case, ranging from stories \cite{ismayilzada2024evaluating, yu2024charpoet}, character generation \cite{wang2024storyverse}, to review writing \cite{cruz2024llm, zhou2024llm}.
Beyond text, LLMs support code generation \cite{liu2024exploring, ugare2024improving}, with HTML generation increasingly used for rapid UI prototyping and automated layout design \cite{calo2023leveraging, yuan2025ui2html, gur2022understanding, toth2024llms}.
Another type of model, Diffusion models, synthesizes data by iteratively denoising a noisy signal \cite{croitoru2023diffusion}.
They excel at producing high-quality visual content, from images \cite{zhou2024generative, zheng2019content} and graphic designs \cite{NEURIPS2023_88a129e4, Makatura2024How, matejka2018dream} to video \cite{ho2022video, unterthiner2018towards}.
These models are typically controlled via textual prompts \cite{ruiz2023dreambooth, lester2021power}.
Crafting effective prompts is challenging \cite{dang2022prompt, zamfirescu2023johnny}, leading to strategies broadly known as ``prompt engineering.''
Few-shot prompting provides examples within the prompt to improve performance \cite{liu2022few, brown2020language}; soft prompting leverages learned continuous vectors to steer the model without changing weights \cite{qin2021learning}; and prompt templates offer structured formats with placeholders for consistent input framing \cite{white2023prompt}.

\subsection{Structured Reasoning and Prompting}

Within the broader topic of prompt design, a key challenge is handling complex tasks that have inherent complicated structures, requiring multi-step reasoning, exploration of alternatives, and integration of interdependent information.
A common solution is to structure the reasoning process into interconnected sub-prompts.
Chain-of-Thought prompting \cite{wei2022chain, yao2024chainofthoughteffectivegraphofthoughtreasoning, mitra2024compositionalchainofthoughtpromptinglarge} guides the model to produce intermediate reasoning steps before the final answer, improving performance on arithmetic, logical, and commonsense tasks.
Tree-of-Thoughts \cite{yao2023tree} extends this by exploring multiple reasoning paths in parallel, enabling deliberate search and branch evaluation.
Graph-of-Thoughts (GoT) \cite{besta2024graph, yao2024chainofthoughteffectivegraphofthoughtreasoning} generalizes these approaches into a dynamic graph where ideas can branch, merge, or be revised.
Despite the advantages, there is no standard method for generating or designing GoTs, which is the gap we aim to fill in.

\subsection{Interfaces and Tools to Support Prompting}

Many tools and interfaces have been developed to support designers to create effective prompts.
PrompTHis~\cite{guo2024prompthis} and ChainForge~\cite{arawjo2024chainforge} provide visual environments for tracking results and testing prompt variations.
PromptAid~\cite{mishra2023promptaid} offers visual analytics for prompt perturbation, while PromptMagician~\cite{feng2023promptmagician} enables multi-level visual exploration in text-to-image generation.
DesignPrompt~\cite{peng2024designprompt} acts as a moodboard for combining images, colors, and text into a single prompt, and DirectGPT~\cite{masson2024directgpt} combines prompts with spatial manipulation.
CoPrompter~\cite{joshi2025coprompter} supports professional users in evaluating how well LLM outputs align with prompt instructions.
Specialized interfaces have also been proposed for particular domains, such as Sel3DCraft~\cite{xiang2025sel3dcraft} for 3D generation and FusAIn~\cite{10.1145/3706598.3714027} for pen-based prompt editing.
Other systems focus on recommending prompt modifications, such as adding, rephrasing, or removing sentences~\cite{santana2025can,10.1145/3706598.3714259, brade2023promptify}.
While these tools enhance prompt quality, most are designed for plain-text prompts, and they still rely on manual editing, making them difficult to scale for complex tasks.
Moreover, most approaches are tied to a specific output modality, limiting their ability to generalize across tasks and applications.

\subsection{Prompt Optimization}

Creating effective prompts for steering generative models can be framed as an optimization problem: the quality of a prompt is only observable after generation, with no access to gradients or structural information.
A common strategy is evolutionary search, where candidate prompts are iteratively generated, mutated, or recombined and then selected by a fitness function \cite{xu2022gps}.
Building on this, PromptBreeder \cite{fernando2023promptbreeder} and EvoPrompt \cite{guo2025evopromptconnectingllmsevolutionary} use LLMs to generate and mutate candidates, while PhaseEvo integrates in-context search with evolutionary operators \cite{cui2024phaseevounifiedincontextprompt} and GAAPO adds specialized heuristics for refinement \cite{secheresse2025gaapo}.
Other optimization methods have also been explored. Automatic Prompt Optimization introduces textual gradient descent, estimating token-level changes that improve outputs \cite{pryzant2023automatic}.
Swarm-based methods treat prompts as interacting particles converging toward better solutions \cite{hsieh2025particle}.
General metaheuristics have also been benchmarked, showing that domain-agnostic search can yield competitive results \cite{pan2023plum}.
Despite their variety, these methods are designed for typical prompts rather than structured prompts, making them unsuitable for graph-based representations.
Further, most of these methods assume the existence of an automatic evaluation function, an assumption that often fails in real-world settings where judgments are subjective and difficult to automate.
Recently, \citet{10.1145/3772318.3791443} introduced preference-guided prompt optimization, allowing users to steer the optimization process through binary preferential feedback.
In contrast, our work enables users to actively co-optimize structured prompts with LLMs through both preferential feedback and direct manipulation.

\subsection{Human-in-the-Loop Optimization}

A complementary line of research is human-in-the-loop optimization (HILO), where systems iteratively generate candidate designs, such as interface layouts or interaction parameters, that are then evaluated by human users or designers.
The evaluation result updates the optimizer and guides subsequent candidates.
HILO has been applied to parametric design problems, including input techniques \cite{10.1145/3313831.3376262,10.1145/3706598.3713603}, VR interactions \cite{10.1145/3613904.3642071,10.1145/3491102.3501850, 10.1145/3772318.3791976, 10.1145/3746059.3747645}, and haptic devices \cite{doi:10.1177/26339137241241313,10024515}, where the goal is to identify the optimal parameter settings.
Beyond involving humans solely as evaluators, \citet{mo2024cooperative} explored cooperative optimization, in which human designers actively contribute their design insights while benefiting from automated exploration of the design space.
Recent work has also leveraged LLM-based reasoning to automate the formulation of optimization problems and the validation of optimization outcomes based on users' verbal preferences \cite{li2026automating}.
Another branch targets visual and creative design, where optimization relies on subjective judgments.
Preferential Bayesian optimization models pairwise comparisons as utility signals \cite{gonzalez2017preferential}, and interfaces such as slider-based control \cite{koyama2017sequential} and gallery-based selection \cite{koyama2020sequential,yamamoto2022photographic} improve efficiency.
A key distinction from our work is that prior HILO approaches assume a well-defined search space, such as bounded parameters or layout options.
In contrast, we aim to optimize graph-structured prompts, which are open-ended and harder to constrain, requiring new methods for scalable human-in-the-loop exploration.

%% file: tex/3-implementation.tex
\begin{figure*}[h]
  \centering
  \includegraphics[width=0.85\linewidth]{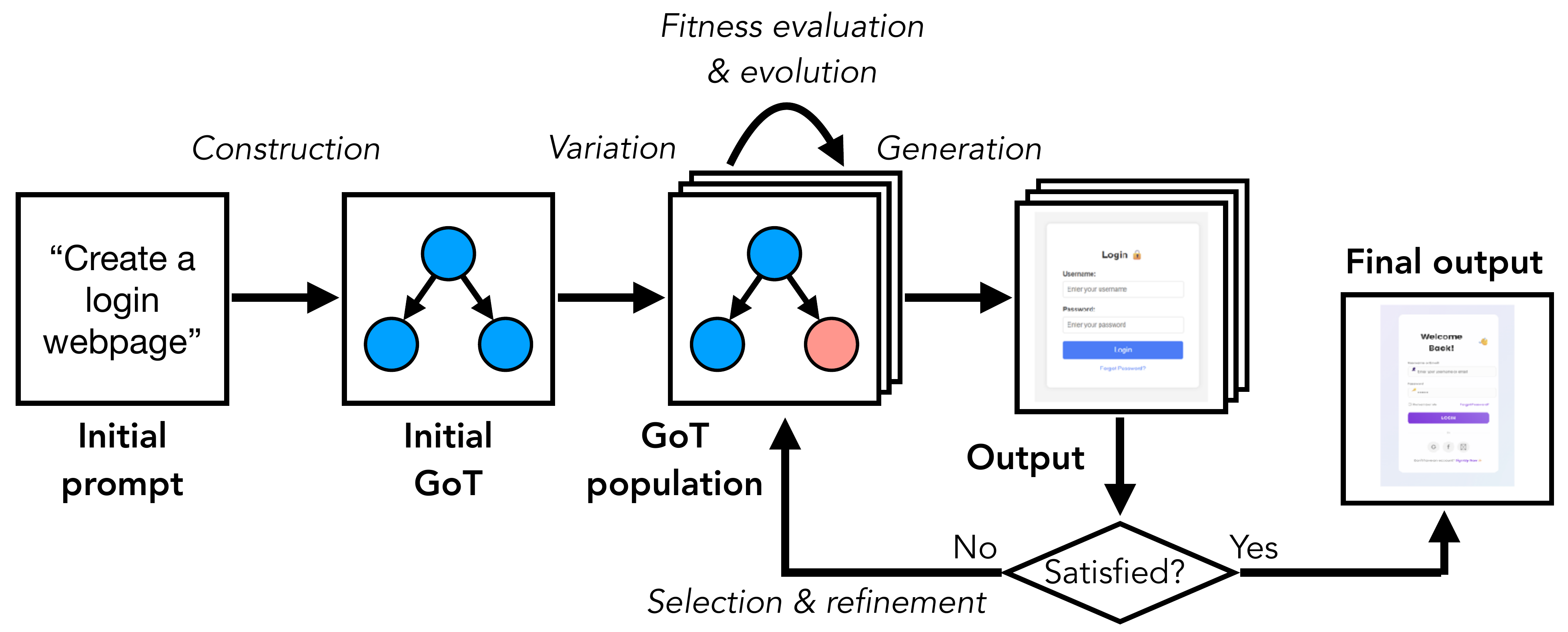}
  \caption{\method workflow. The process begins with the user providing an initial prompt, which may be high-level, ambiguous, or even under-specified. The Initial GoT Generator constructs a first Graph-of-Thoughts (GoT) in a step-wise manner, which is then varied into a GoT Population and fed into the target model to produce initial outputs. In each iteration, the user selects their preferred outcome and can optionally refine the corresponding GoT to better align with their intent. The system evolves the GoT population through fitness evaluation and variation, generating new outputs until the user is satisfied.
  }
  \Description{A workflow diagram showing how an initial textual prompt is converted into a graph, varied into a population of candidate graphs, and passed to a generative model. Users select and refine candidates, while the system evaluates fitness and evolves the population. The process repeats until the user is satisfied.}
  \label{fig:workflow}
\end{figure*}

\section{Human-LLM Graph-of-Thoughts Co-Optimization}
\label{sec:implementation}

We present \method, a novel workflow that \emph{enables human users and LLMs to collaboratively refine structured prompts through iterative interaction}.
In this workflow, users provide preferences and optionally edit parts of a structured prompt, while LLMs generate candidate variations and improve both the structure and content of the prompt over time.
Our \method is built upon Graph-of-Thoughts (GoT), which is the most generalized form of structured prompts. 
Each node specifies an aspect of the generation goal, and edges capture semantic or logical dependencies. 
In our setting, the GoT is a directed acyclic graph in which each node contains a \textit{thought} (high-level instruction) and a \textit{decision} (low-level action plan). 
We will expand this design in \autoref{sec:encoding}.
A GoT's edges encode two types of relationships: (1) parent-child, representing hierarchical abstraction across layers, and (2) sibling, representing lateral dependencies within a layer. 
This graph-based structure enables partial edits, compositional reasoning, and fine-grained control over complex outputs. More detailed properties of GoT are presented in the original paper \cite{besta2024graph}.

In addition to human edits, \method relies on LLM-based optimizers to efficiently explore GoT variations. 
This iterative workflow is presented in \autoref{fig:workflow}.
We chose an Evolutionary Algorithm (EA)-based approach \cite{fernando2023promptbreeder, guo2025evopromptconnectingllmsevolutionary, cui2024phaseevounifiedincontextprompt} because it is the most practical approach among other optimization techniques. 
At each iteration, the LLM generates a population of candidate GoTs by applying EA's variation operators such as mutation and crossover.
Each candidate is used to produce an output from the target generative model.
Users then review the outputs, select preferred candidates, and optionally refine the corresponding GoT through direct edits (e.g., adding, removing, or modifying nodes).
Users can also pin nodes to preserve important aspects across iterations.
To summarize, LLMs efficiently explore variations of structured prompts, while user edits provide targeted guidance toward desired outcomes.

While other optimization paradigms are possible, many assume either fixed representations (such as Bayesian optimization \cite{shahriari2015taking}) or intensive training data (such as reinforcement learning \cite{bai2022training}). 
In contrast, GoTs define an open-ended evolving search space, where both structure and content with nodes change over time. LLM-based EA provides a flexible and representation-agnostic mechanism for exploring such spaces, making it well-suited for our goal.

\subsection{Core Elements in \method}

\method consists of the below four core elements.

\paragraph{1. Target Generative Model}  
The target model is any generative model that takes textual prompts as input and produces a corresponding output. This can include large language models (LLMs), vision-language models (VLMs), diffusion models, motion generation models, etc. The role of the target model is to realize the final design or content based on the GoTs.

\paragraph{2. Initial GoT Generator}
An LLM is first used to translate the user's initial high-level instructions into a structured Graph-of-Thoughts (GoT).
The Initial GoT Generator then perform the initial GoT variation to derive a first set of GoT Population.

\paragraph{3. LLM-based Evolutionary Algorithm (LLM-based EA)}
In each iteration, a small batch of candidate GoTs and their corresponding outputs is generated through an evolutionary algorithm (EA) guided by an LLM.
The GoT is iteratively refined by combining EA with LLM-based semantic modifications.
Starting from the human-selected or human-edited parent GoT, the EA computes fitness values, based on semantic similarity estimates and user preferences, and identifies promising parents.
The LLM-based EA then applies variation operators such as mutation or crossover to the mutable nodes, producing new candidate graphs.

\paragraph{4. Human User}  
At the core of \method is the human serving as an active co-optimizer who can externalize intent, reinterpret intermediate results, and guide the generative process.
The user serves both as the source of high-level intent and as the guiding evaluator throughout the optimization process. In each iteration, the user selects the most promising candidate or directly edits some nodes in their preferred GoT to better express their intents or goals.

\subsection{Key Steps in the \method Framework}
\label{sec:key-steps}
\autoref{fig:workflow} illustrates the high-level workflow of \method.
\paragraph{Step 1: Initial GoT Construction}  
The \method begins with the user providing an initial prompt that specifies their goals, constraints, and context. 
This prompt is expanded into a structured GoT by the Initial GoT Generator, which incrementally constructs the graph from the root node downward. 
Each node represents a sub-prompt with two levels of instructions (\textit{thought} and \textit{decision}), while edges encode semantic or logical dependencies such as hierarchical abstraction or conditional sequencing.

\paragraph{Step 2: Initial Variation and Generation}  
Once the initial GoT is derived, the Initial GoT Generator varies it into the first batch of candidate GoTs, which we refer to it as GoT Population.
These variations explore both alternative topologies (different graph structures) and alternative content (different node-level instructions).
Each GoT is then fed into the target model, leading to an output.

\paragraph{Step 3: User Selection and Refinement}  
In this step, the user provides feedback that steers subsequent evolution. 
After reviewing the generated outputs, the user selects the most promising GoT and refine it through direct edits. 
Edited nodes are then \emph{pinned}, ensuring they remain fixed in all future generations. 
Users may also pin additional nodes without edits if they align with their implicit goals. The resulting selected or edited GoT becomes the \emph{reference graph} for the next iteration, anchoring the search process to the user’s evolving intent.

\paragraph{Step 4: Fitness Evaluation and Selection}  
At each generation, the system must decide which candidate GoTs are most promising and should serve as parents for the next round of evolution. 
This requires two components: (1) a \textit{fitness function} to evaluate how well each candidate aligns with the user’s implicit goals, and (2) a \textit{selection mechanism} to preferentially propagate stronger candidates while maintaining diversity.

The fitness function quantifies the similarity of a candidate graph $G_c$ to the current reference graph $G_f$, which reflects the user's most recent preferences or edits. Because user intent is expressed both in structure (graph topology) and in content (node prompts), we combine two measures: structural similarity via normalized graph edit distance, and semantic similarity via cosine similarity of graph embeddings. The combined fitness is:

\begin{equation}
\text{Fitness} = \alpha \cdot S_{\text{structure}} + (1 - \alpha) \cdot S_{\text{content}}.
\label{eq:fitness}
\end{equation}

\noindent The structural similarity is computed as such: 
\begin{equation}
S_{\text{structure}} = 1 - \frac{d_{\text{edit}}(G_c, G_f)}{d_{\max}}.
\label{eq:structure}
\end{equation}

\noindent $d_{\text{edit}}$ is the graph edit distance; $d_{\max}$ is the maximum edit value, which is the number of edges of both graphs combined (the cost of reconstructing the whole graph).
We compute semantic similarity as the cosine similarity between the embedding vectors of the candidate and reference graphs, which is a common practice to compute the semantic similarity. 
The exact model to compute the embedding can vary depending on the tasks and preferences.

Once fitness scores are computed, the LLM-based EA chooses the candidates that can serve as parents for the next generation. 
We retain the top-$k$ candidates to ensure better performers persist, and then apply a probabilistic softmax over their fitness values:

\begin{equation}
P_{\text{parent}}(i) = \frac{e^{\beta \cdot \text{Fitness}(i)}}{\sum_{j=1}^{k} e^{\beta \cdot \text{Fitness}(j)}},
\label{eq:parent_prob}
\end{equation}

\noindent where $i$ and $j$ index the retained top-$k$ candidates, and $\beta$ is an inverse temperature parameter controlling
selection pressure.
After this step, the parent GoTs are determined for generating the next batch of candidates via variation operations.

\begin{figure}[h]
  \centering
  \includegraphics[width=\columnwidth]{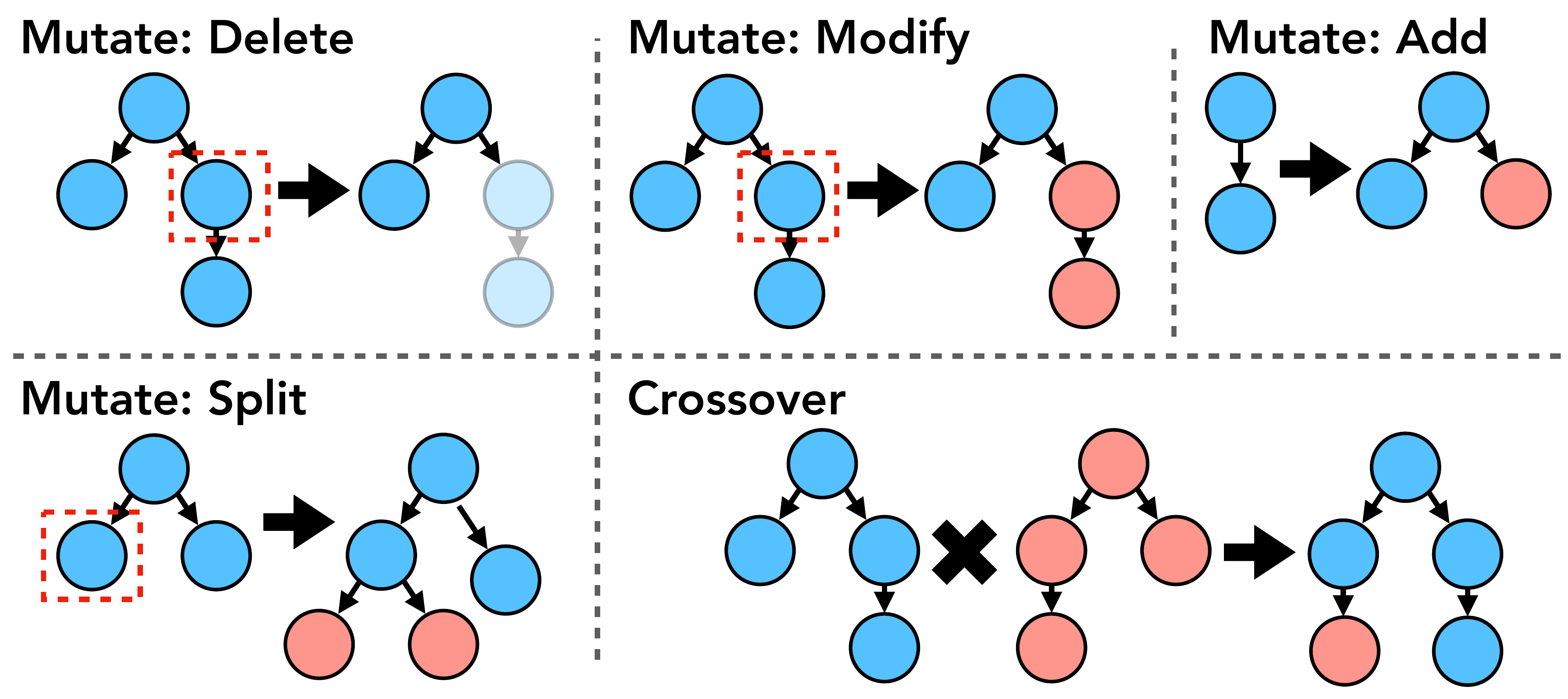}
  \caption{Illustration of variation operations. The details are given in the \autoref{sec:key-steps}, Step 5.
  }
  \Description{Five diagrams illustrating graph variation operations: node deletion, modification, addition, splitting, and crossover. Blue circles represent existing nodes, while red circles indicate new or modified nodes. Crossover exchanges substructures between two parent graphs.}
  \label{fig:variation}
\end{figure}

\paragraph{Step 5: Evolution Variation (Mutation and Crossover)}
New GoTs are generated by applying variation operators from the LLM-based EA (illustrated in \autoref{fig:variation}).
These operators fall into two categories: \emph{mutation}, which introduces local changes to a graph's structure or content, and \emph{crossover}, which recombines larger substructures from two parents to create novel offspring. 
To preserve alignment with user intent, we explicitly instruct the LLM to preserve all user-pinned nodes throughout the variation process.
Although this mechanism relies only on the LLM following the instructions, we observed no violations during our pilot tests or user study.
Each offspring GoT may result from mutation, crossover, or a combination of both. In some cases, crossover is followed by mutation to further refine the new structure.
The retained top-$k$ candidates and the newly generated offspring GoTs together form the new GoT Population.
We expand the details of the evolution operations below.

\textbf{Mutation} operates at the node level and modifies individual components. 
Specifically, mutation includes the below types of operations.
(1) \textit{Node deletion}, where the selected node and all its dependent children are removed while keeping independent siblings intact.
(2) \textit{Node splitting}, where a leaf node (the one without a child node) is selected, and 2-4 child nodes are generated by the LLM-based GoT generator.
(3) \textit{Modification}, where the LLM modifies the content within a node and updates its descendants accordingly. 
(4) \textit{Node addition}, a random node is selected to be a parent, and a node is added below this node. LLM then supports filling in its content. 
\textbf{Crossover}, on the other hand, operates at the subtree level. The EA module identifies swappable subtrees (e.g., both describing visual style but with different details) across two parent graphs. 
This identified pair of such subtrees is then exchanged, ensuring structural coherence while introducing diversity.

\paragraph{Step 6: Iteration and Termination}  
Steps 3–5 repeat across multiple generations, with each cycle progressively refining the GoTs. The process terminates when the user is satisfied with the output. 
The final selected or edited GoT is then passed to the \textbf{target generative model}, which produces the final output (e.g., text, image, or code) based on the fully evolved representation.

\subsection{Interaction mechanisms enabled by structured prompts}

The graph-structured representation enables three complementary interaction mechanisms in the co-optimization process. 
First, it enables focused and localized refinement, which allows users to explicitly modify specific aspects of their design without reconstructing the entire prompt. 
Second, it supports preservation of satisfactory decisions: users can pin individual nodes to retain design decisions they are already satisfied with while continuing to improve other aspects. 
Third, it integrates human guidance and automated LLM-driven design exploration. Users can determine which aspects require explicit  intervention and which can be delegated to the LLM for searching for better variations.  
These mechanisms jointly enable users to flexibly switch between manual specification and automated exploration throughout the design process.

\section{Implementation Details of \method}
\label{sec:implementation}

\subsection{Encoding GoTs}
\label{sec:encoding}

In our GoT, each node consists of two parts: a \textit{thought} and a \textit{decision}. The \textit{thought} expresses a high-level idea or design consideration, while the \textit{decision} specifies the low-level, concrete action to realize that idea. 
For example, in the design of a webpage, a node focusing on the search bar might have \textit{thought} being ``considering the visual design of the search bar'' and \textit{decision} bing ``white background with a square outline.''
This separation of thought and decision has two rationales. 
First, it encourages \textit{hierarchical reasoning}: thoughts provide an abstract layer that can be decomposed into more detailed decisions, allowing the LLM-based EA easier to expand or refine at the decision layer.
Furthermore, it supports \textit{flexible variation}: evolutionary operators can modify either the thought (to reframe the design direction) or the decision (to change only the implementation detail) depending on the required level of exploration.

There are two established strategies for providing the GoTs as input for a target generative model. 
In the \textit{node-level approach}, each node is provided to the model sequentially, producing a series of outputs that correspond to the different nodes \cite{wu2022ai, wu2022promptchainer}. 
The output of one node, together with the content of the next node, becomes the input for subsequent steps. 
While this approach offers fine-grained control and better transparency for the output of each step, it is computationally expensive and may introduce inconsistencies across nodes. 
Moreover, certain models can not accept intermediate outputs as inputs, such as diffusion models for image generation or VLMs.
In contrast, the \textit{graph-level approach} encodes the entire GoT into a single structured input, prompting the target model to generate one unified output \cite{yao2024chainofthoughteffectivegraphofthoughtreasoning, wen2023mindmap}. 
This strategy ensures consistency and efficiency, and it generalizes more across all text-based models. 
In \methodnospace, we adopt the graph-level approach mainly to ensure its generalizability.
Concretely, the entire GoT is encoded into a JSON file, where each node is represented as an object containing its \texttt{thought} and \texttt{decision}, and edges are recorded as adjacency lists specifying parent-child and sibling relationships.

\subsection{Initial GoT Generator}

The Initial GoT Generator is a large language model.
We use GPT-4o API, whose behavior is driven by textual instructions, which are provided in the \autoref{appendix:meta-prompts}.  
The construction of the initial GoT is stepwise: The Initial GoT Generator considers the initial prompt and generates the origin node. 
Following that, it generates 2-4 child nodes based on the initial prompt and the root node. 
This goes down until a maximum layer is met (note, this threshold is only for the initial generation). 
We define the max-layer as 3 to ensure efficiency, but this value can vary depending on the complexity of the tasks.
The Initial GoT Generator first constructs all the \textit{thoughts}, from root to the last layer; after each layer of \textit{thoughts} is created, the Initial GoT Generator further inserts additional dependency besides parent-child pairs. 
Then it will start again from the root to fill in the \textit{decisions}, based on the sequence of dependency and consistency with all the surrounding nodes.

\subsection{LLM-based EA}  

Our evolutionary algorithm is implemented on top of the GPT-4o API. 
Here, we detail the hyperparameter settings that control the behavior of the evolutionary process. 
For the fitness function (\autoref{eq:fitness}), we set $\alpha = 0.3$. 
For computing content similarity, node texts are embedded using the \texttt{text-embedding-3-small} model. At each generation, we retain the top $k=3$ candidates and generate 7 new offspring, resulting in a population size of 10.  
We set the softmax inverse temperature to $\beta = 2$ (\autoref{eq:parent_prob}). 
The combination of top-\(k\) filtering and softmax sampling balances exploitation and exploration. Top-\(k\) filtering restricts the selection to high-fitness candidates, while softmax sampling maintains diversity by allowing candidates with different fitness values to serve as parents, rather than deterministically selecting the highest-fitness candidate.

Variation operators are applied probabilistically. The probability of applying crossover followed by mutation is set to 0.56, encouraging exploration through recombination. Mutation-only is set to 0.33, while crossover-only is set to 0.11, as crossover alone does not introduce new content. 
For each offspring, we apply 3--5 random mutations to diversify the graph without drifting too far from user intent.  
Each type of mutation action is sampled independently with
its own probability: modification (0.2), split (0.4), deletion (0.2), and addition (0.4). 
The detailed textual instructions are provided in \autoref{appendix:meta-prompts}.

These hyperparameter settings were derived from preliminary pilot tests and reflect practical design choices tailored to our tasks and computational budget. 
Importantly, these settings are not universally optimal configurations; others should explore settings that best fit their applications, scope, and budgets.
\method offers parameters that govern key trade-offs. For example, $k$ balances exploitation and diversity, $\alpha$ controls structural versus content similarity, and $\beta$ modulates selection pressure. The probabilities of variation operators and mutation actions further determine how aggressively the graph evolves. Together, these parameters provide a flexible mechanism for adapting \method to different tasks and available resources.

\subsection{Canvas App and Generating the Outcomes}

To support interaction with GoTs, we implemented an interactive application with a graphical user interface. 
The interface can be connected to different online models (e.g., text generation, HTML, image synthesis). 
Parts of the interface is shown in \autoref{fig:canvas}.
We also present the system prompt used in the generative process in \autoref{appendix:meta-prompts}.

The workflow begins with the user entering an initial prompt, which triggers the creation of the initial GoT population and their corresponding outputs (e.g., webpages). 
The outputs are displayed side by side with their GoTs, allowing users to compare multiple variants and select their preferred one.
We present the system prompt that remain fixed to steer the overall generation behavior  
For refinement, users can interactively edit any node in the GoT. 
Available editing actions include adding a child node, deleting a node and its descendants, splitting a node into multiple children, or modifying the node's content. 
Each edit can be followed by generating new outputs, enabling iterative refinement. 
Once the user confirms, the LLM-based EA produces the next population of GoTs and their outputs, initiating a new iteration of the co-optimization process.

\begin{figure*}[h]

  \centering
  \includegraphics[width=0.8\linewidth]{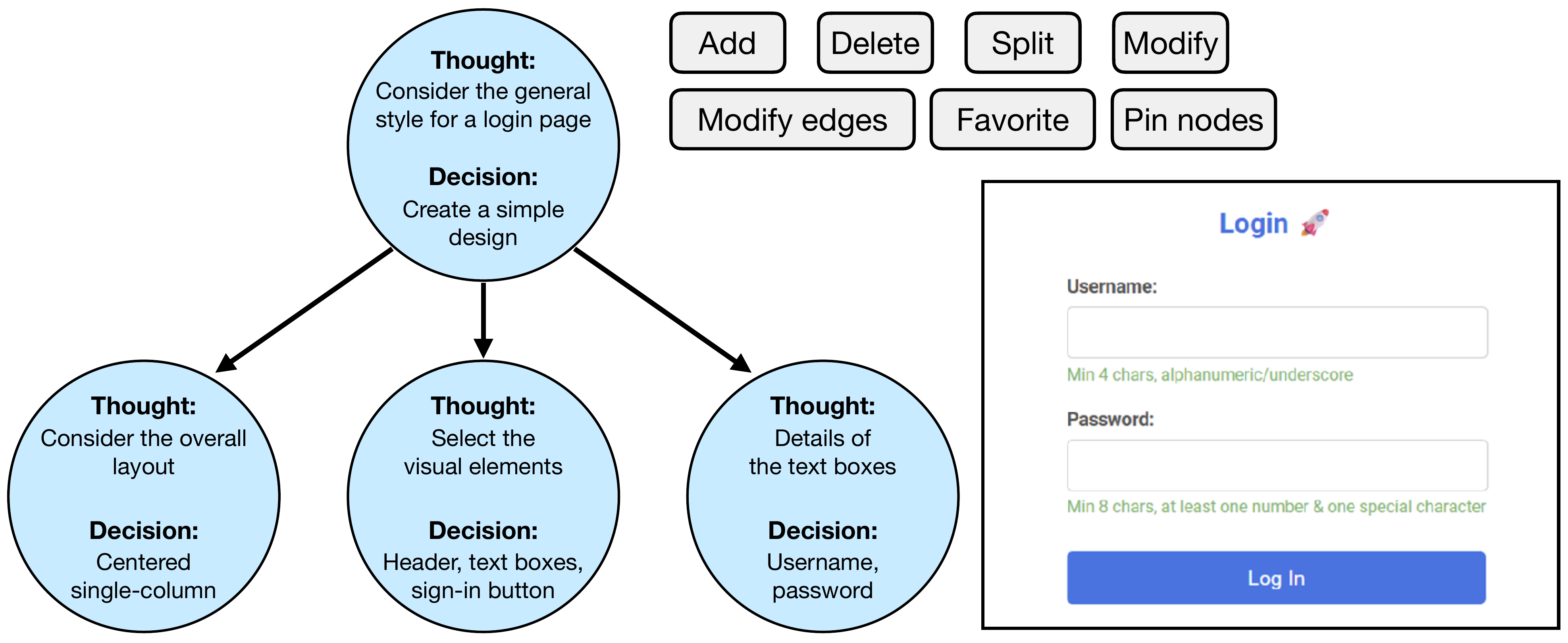}
  \caption{Our Canvas interface with designing a log-in page as an example. After clicking \textbf{Favorite} to choose the most promising GoT for further refinement, the user can apply actions such as \textbf{Add}, \textbf{Delete}, \textbf{Split}, \textbf{Modify}, or \textbf{Modify Edges}. Finally, \textbf{Pin nodes} allows the user to lock the content of a node for subsequent iterations.
    }
    \Description{An example of the Canvas interface for generating a login webpage. Connected nodes contain thoughts and decisions about the overall style, layout, visual elements, and text boxes. Editing controls appear above the generated webpage preview, including options for adding, deleting, splitting, modifying, selecting, and pinning nodes.}
  \label{fig:canvas}
\end{figure*}

%% file: tex/4-evaluation.tex
\section{User Study: Webpage Generation}

We conducted a user study to evaluate the effectiveness of \method in a generative design scenario: webpage creation in HTML. 
We compared our approach against two baselines.
To approximate realistic web design task, participants were asked to view a target webpage and replicate it.
We employed two established instruments: NASA-TLX for subjective workload and the Creativity Support Index (CSI) for perceived support of creativity.

\subsection{Experimental Design}

We adopted a within-subjects design with three conditions (methods), counterbalanced using a Latin square. 
In all conditions, participants interacted with the same underlying generative model (Gemini 2.5 Flash API) to create webpages in HTML, but the interaction method differed: \method, \chat (a dialogue-based interface), and \EAonly (a preference-guided GoT evolution method). 
Across conditions, participants shared the same overall goal: to replicate a target webpage. 
Target webpages were drawn from four categories of webpages, each containing four distinct examples. 
To mitigate learning effects, categories were randomly assigned such that each participant encountered a different category for each method.  
Participants were instructed to replicate the overall structural composition (layout, arrangement of UI elements) and the visual style of the target webpage, until they were satisfied with the outcome.
Each condition allowed up to five iterations, though participants could stop early if they reached a satisfactory result.  
Note, with three conditions and five iterations, the study duration is roughly 100 - 120 minutes, increasing more conditions or iterations may introduce fatigue. 

We deliberately chose a webpage-replication task to provide a consistent design target against which the different methods could be compared, following established evaluation practices in interface generation \cite{si2025design2code, beltramelli2018pix2code, 10.1145/3772318.3791443}. 
Our three-person pilot study also revealed that, in open-ended webpage design tasks without a predefined target, participants often lacked clear direction and reported satisfaction after only one or two iterations, limiting our ability to meaningfully compare different workflows.
While replication differs from open-ended creative design, it still requires participants to articulate design intent, explore alternative implementations, and iteratively refine the generated outcomes.

\subsection{Webpage Categories}

We selected four representative categories of webpages as targets for replication:  
(1) \textbf{Commercial webpages}, featuring product listings and item details;  
(2) \textbf{News webpages}, primarily composed of text articles accompanied by images;  
(3) \textbf{Video streaming webpages}, dominated by video content and channel layouts; and  
(4) \textbf{Travel booking webpages}, characterized by search filters, booking panels, and image galleries.  
We present one example webpage from each category in \autoref{appendix:webpages}.

To ensure the design complexity was comparable across categories, we analyzed the example webpages with two proxies: (a) the Document Object Model node count, and (b) the total number of visual items, defined as the sum of clickable elements, text blocks, thumbnails, etc.  
The analysis confirmed that the categories are comparable in complexity, with details presented in \autoref{appendix:complexity-analysis}

\subsection{Methods and their underlying Workflows}

We evaluated three interaction methods for webpage generation. 
We implemented two baselines: manual plain-text prompt editing (\chat) and automatic GoT evolution (\EAonly). 
Each method embodies a distinct workflow, reflecting different balances between automation and human involvement, and we aim to highlight the unique advantages of human–LLM co-optimization.

\textbf{1. \chat}:  
This method reflects the most common interaction with generative models: direct plain-text dialogue. 
Participants manually provide prompts to the model and, after inspecting the outputs, refine their instructions through further textual prompts. 
All prior conversation is preserved as context for subsequent generations. 
It offers the greatest human agency and flexibility, but also demands the most manual effort.

\textbf{2. \EAonly (Automatic optimization on GoT)}:  
This method closely resembles \method but removes human editing. 
Participants can provide their intent in the initial prompt. 
Then, they can only express preferences by selecting their favored outputs, which then guide the LLM-based EA to evolve the next generation of GoTs. 
This workflow leverages structured prompts to capture details and dependencies and the strengths of LLM-based EA, representing the highest automation.
However, without user edits, such automated searches risk producing outputs misaligned with user intent.

\textbf{3. \method}:  
Our \method workflow aims to balance between automatic exploration with manual steering, preserving user agency while reducing workload. 
Our proposed CoGraph serves an integrated workflow rather than isolating the effects of individual interaction mechanisms. As graph editing operations and node pinning are complementary and often interdependent, we evaluate their combined contributions. We further acknowledge that the three conditions involve different amounts of computational resources and user effort within each iteration, which we report in \autoref{sec:results}.

\begin{figure*}[h!]
  \centering
  \includegraphics[width=\linewidth]{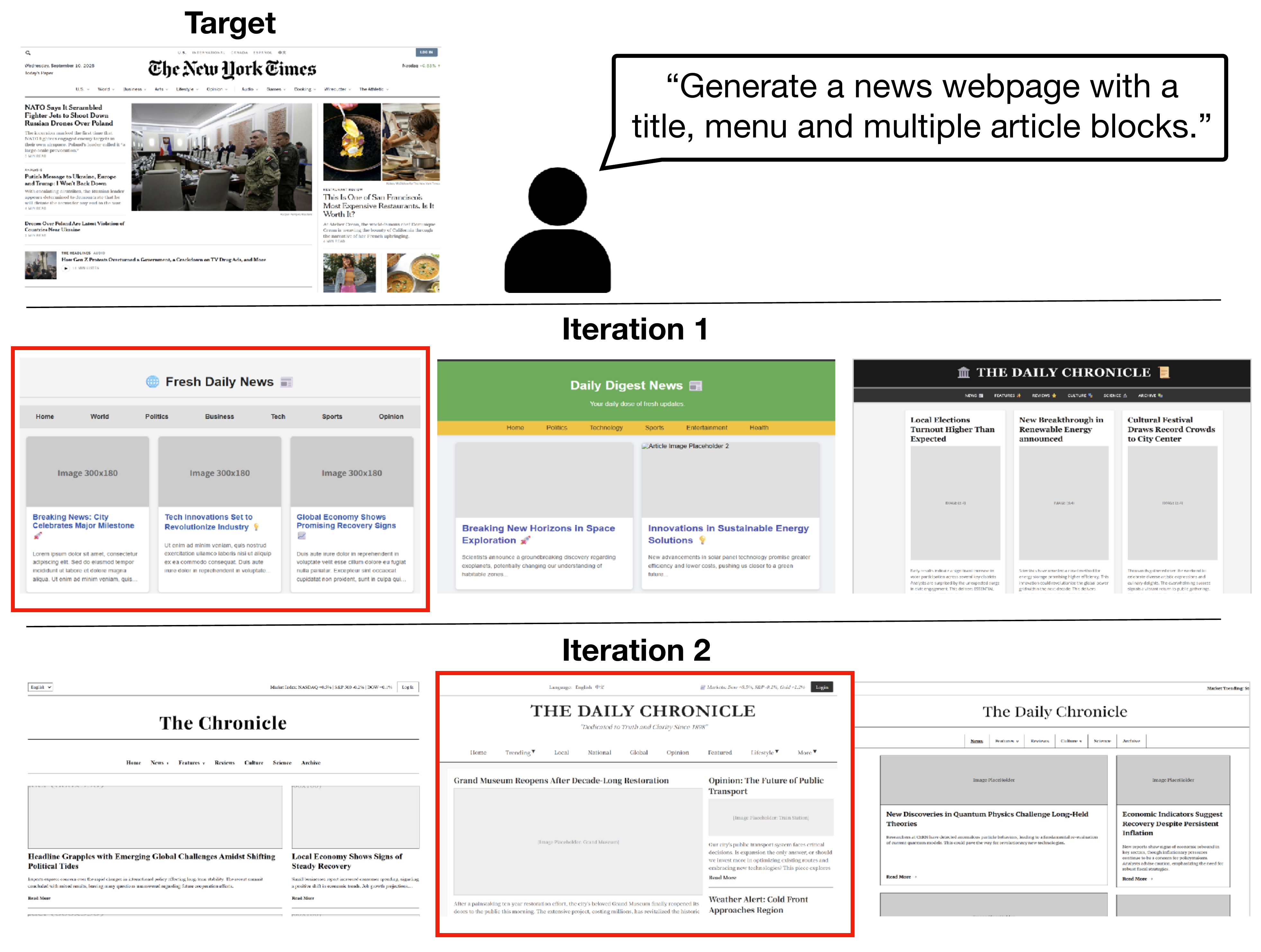}
  \caption{Example webpage generation outcomes using \method during the first two iterations of a participant’s session; the red frame indicated the participant's choice in that iteration. We showed that a generated result that has similar layout and visual style can be reached within two iterations. 
    }
    \Description{A reference news webpage and an initial textual prompt are shown above two rows of generated webpage candidates. Each row contains three candidates, with the participant's preferred candidate outlined in red. The selected webpage in the second iteration more closely resembles the reference layout and visual style.}
  \label{fig:example-web}
\end{figure*}

\begin{figure*}[h]
  \centering
  \includegraphics[width=\linewidth]{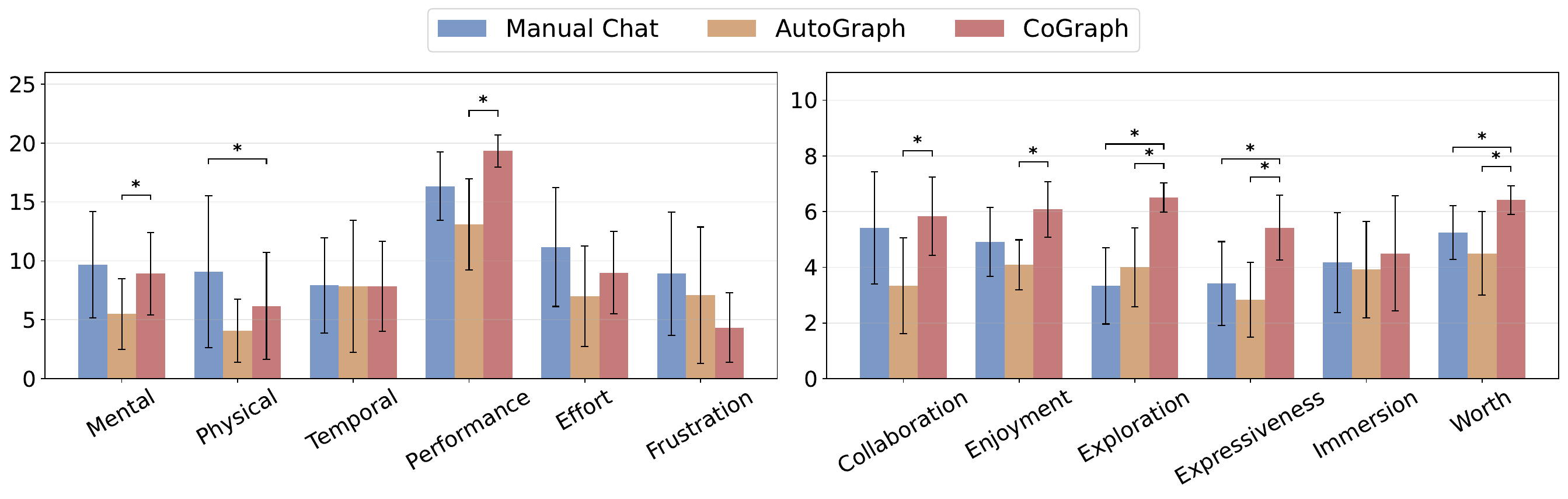}
  \caption{The results of NASA-TLX questions (left) and CSI questions (right).
   (means and standard deviations, *: $p < 0.05$)}
   \Description{Two grouped bar charts comparing Manual Chat, AutoGraph, and CoGraph across NASA-TLX and Creativity Support Index dimensions. Error bars represent standard deviations, and asterisks indicate statistically significant differences. CoGraph receives higher perceived performance ratings than AutoGraph and higher exploration and expressiveness ratings than both baselines.}
  \label{fig:nasa}
\end{figure*}

\subsection{Participants and Apparatus}
We conducted our study on a Windows 11 laptop with an Intel\textsuperscript{\textregistered} Core\texttrademark{} i9-13900H CPU and an additional 24-inch monitor was attached.
Twelve participants (7 female, 5 male), aged 22–31 years (std=2.68), were recruited.

\subsection{Procedure}

The study began with a brief introduction to the task and the three conditions. Participants then completed a 15-minute warm-up session to familiarize themselves with the interface, GoT manipulation, and workflow. During this session, participants were tasked to create a simple login page using our Canvas interface.

For each condition, participants were then presented with a target webpage to replicate. 
They were instructed to capture the structural composition (layout, UI elements) and the visual style of the target, but not the exact text content. 
The three conditions differed in workflow, and each condition allowed up to five iterations, based on pilot testing which showed this was sufficient for participants to reach satisfactory outcomes while keeping each condition under 30 minutes to avoid fatigue.  
While the interaction budget was set to be five iterations per condition, participants could exit earlier if they reached a satisfactory design. 
We recorded the number of iterations required.
One iteration corresponded to a single round of interaction: a chat exchange in \chat, a selection plus evolution in \EAonly, or edits plus evolution in \method.  
After each condition, participants completed questionnaires measuring workload (NASA-TLX~\cite{hart1988development}) and creative support (CSI~\cite{Cherry2014QuantifyingTC}).
Finally, a short open-ended interview was conducted for understanding their experience. 
The entire session lasted about 100 - 120 minutes.

%% file: tex/5-results.tex
\subsection{Results}
\label{sec:results}

\autoref{fig:example-web} shows an example generated webpage using \method.
In \autoref{appendix:web-examples}, we further provide the comparison of generated outcomes using different methods from the same participant as well as the visualization of GoT evolution. 
Below is the statistical and qualitative analysis from the user study.

\textbf{\method helped participants obtain satisfactory results in fewer iterations than the other two baseline conditions.} 
We first examined the \textbf{iterations for reaching satisfaction}. 
Using \methodnospace, participants stopped at 2.5 iterations (std=0.52), compared to 4.5 iterations using \chat (std=0.67) and 4.25 iterations with \EAonly (std=0.75). A Friedman test confirmed a significant effect of condition on iteration count (\friedman{2}{19.82}{<}{0.05}), and post-hoc Wilcoxon tests with Bonferroni correction indicated that \method required significantly fewer iterations than both \chat (\wilcoxon{0.000}{<}{0.05}) and \EAonly (\wilcoxon{0.000}{<}{0.05}).

\textbf{Participants actively utilized the three interaction mechanisms enabled by structured prompts.}
To better understand how participants interacted with the GoTs, we further analyzed their interactions in \methodnospace.
For \textit{localized refinement}, participants performed an average of 3.92 node modifications (std=1.54), 2.11 node additions (std=0.97), 0.53 node splits (std=0.20), 0.26 node deletions (std=0.15), and 0.77 edge modifications (std=0.21) per iteration.
Participants generally found that editing nodes and pinning decisions made the process feel \textit{``more organized''} (p2), \textit{``less random''} (p10), and \textit{``easier to control details''} (p5).
For \textit{preservation of satisfactory decisions}, participants performed an average of 2.35 node-pinning actions (std=0.73) per iteration.
P11 noted that they could \textit{``quickly lock in the parts that worked well and let the system handle the rest.''}

Regarding the aspect of \textit{human guidance alongside automated exploration}, participants combined direct graph editing with preference-based selection, performing an average of 1.32 candidate selections (std=0.27) per iteration, compared to 1.51 in \EAonly.
In comparison, each iteration in \chat involved a single interaction, namely providing or refining the textual prompt.
Many participants described the GoT as a detailed version of auto-completion of many small decision-making steps.
To them, the system \textit{``fills in the obvious or implicit decisions so I don't have to type everything out.''} (p9)
P2 shared that it felt like \textit{``having an auto-completion of my design choices,''} which let them focus on specific adjustments rather than specifying every detail.
Other participants also shared positive feedback on the automatically generated design alternatives, noting that it \textit{``felt like AI was helping me out with more ideas''} (p1) and that the variety of options \textit{``gave me ideas I wouldn't have thought of myself''} (p6).
The interaction counts and participant feedback clearly demonstrate how participants utilized structured prompts to selectively refine and preserve design decisions while benefiting from automated exploration.

\textbf{Participants using \method considered themselves achieving better performance in the task comparing to \EAonly.}  
We analyzed the results of NASA-TLX questions (presented in \autoref{fig:nasa}). 
For Performance, we observed a significant effect, with Friedman tests confirming a main effect of condition on performance ratings (\friedman{2}{18.32}{<}{0.05}). 
Post-hoc tests showed a significant difference between \method and \EAonly (\wilcoxon{0.000}{<}{0.05}). 
Specifically, \method resulted in 19.33 on average in this question (std=1.37), whereas \EAonly achieved 13.08 on average (std=3.87). 
This indicates that the ability to directly edit and pin nodes gave participants a stronger sense of control and accomplishment in completing the replication task.  
Through interview, we learned that participants generally found \textit{``it was easier to correct mistakes by directly changing the graph''} (p4). 
Meanwhile, the participants could not edit in the \EAonly approach, so they generally felt the designs were unsatisfactory.

We also found a significant effect on Mental Demand using Friedman test (\friedman{2}{11.91}{<}{0.05}), where \method  (M=8.92, std=3.50), demands significantly higher than the \EAonly condition (M=5.50, std=3.00; \friedman{2}{11.91}{<}{0.05}). 
This result is consistent with the different interaction requirements of the two conditions: while participants in \EAonly expressed their preferences through selection, \method additionally allowed participants to make decisions about which parts of the GoT to edit or preserve.
Finally, examining Physical Demand which also differed significantly across conditions (\friedman{2}{13.86}{<}{0.05}), we found that the \chat condition had an average score of 9.08 (std=6.46), while \method resulted in a mean score of 6.17 (std=4.55). 
The difference was significant (\wilcoxon{0.0}{<}{0.05}), suggesting that participants perceived lower physical demand when using \method than when using \chat.

\textbf{\method achieved higher mean visual fidelity.}
We further evaluated the visual fidelity of the final generated webpages with respect to their corresponding target webpages.
Following \citet{si2025design2code}, three metrics were employed: CLIP similarity, color similarity, and block similarity.
CLIP similarity captures overall visual similarity, color similarity measures perceptual color similarity between matched elements, and block similarity quantifies the extent to which visual elements are reproduced.
For each condition, we report the mean and standard deviation of these scores across participants, comparing each participant's final webpage against its target webpage.
For CLIP similarity, \method achieved an average score of 0.886 (std=0.063), compared to 0.767 (std=0.120) with \chat and 0.683 (std=0.052) with \EAonly.
For color similarity, \method achieved 0.879 (std=0.078), compared to 0.812 (std=0.110) with \chat and 0.650 (std=0.058) with \EAonly.
Similarly, for block similarity, \method achieved 0.879 (std=0.062), compared to 0.840 (std=0.105) with \chat and 0.740 (std=0.012) with \EAonly.
These results complement participants' subjective assessments, showing that the fewer iterations observed with \method did not come at the expense of visual quality.

\textbf{\method generally supports better creativity activities.}  
Although our study involved a replication task rather than an open-ended creative task, participants still needed to explore alternative implementations and express their design intent.
We therefore use the CSI to assess participants' perceived support for these activities, which is a practice consistent with prior work \cite{li2025efficient, 10.1145/3491102.3501850}.
Analysis of CSI for perceived creativity support revealed several significant differences across the methods, including Collaboration (\friedman{2}{12.92}{<}{0.05}), Enjoyment (\friedman{2}{12.41}{<}{0.05}), Exploration (\friedman{2}{18.59}{<}{0.05}), Expressiveness (\friedman{2}{11.73}{<}{0.05}), and Result Worth Effort (\friedman{2}{15.84}{<}{0.05}).

We then conducted post-hoc analysis, which shows the advantages of \method over the other baselines.
First, \method led to better scores than \EAonly in most questions. 
For Collaboration, \method (M=5.83, std=1.40) is significantly higher than the score of \EAonly (M=3.33, std=1.72; \wilcoxon{0.0}{<}{0.05}). 
For the Enjoyment level, \method (M=6.08, std=1.00) is significantly higher than the score of \EAonly (M=4.08, std=0.90; \wilcoxon{0.0}{<}{0.05}). 
Similarly, for Exploration, \method (M=6.50, std=0.52) is significantly higher than \EAonly (M=4.00, std=1.41; \wilcoxon{0.0}{<}{0.05}). 
This shows that while \EAonly can create diversified outcomes, they are not effective explorations.
As p11 reflected, ``\textit{there were differences in these suggested designs, but they are not what I needed.}'' 
For Expressiveness, \method (M=5.42, std=1.16) is higher than \EAonly (M=2.83, std=1.34; \wilcoxon{0.0}{<}{0.05}). 
Lastly, for the aspect of ``Result Worth Effort,'' \method (M=6.42, std=0.51) is again higher than \EAonly (M=4.50, std=1.51; \wilcoxon{0.0}{<}{0.05}).  
Again, \method allowed participants to externalize their ideas, experiment with structural changes, and refine details, which directly contributed to higher ratings across these questions.

\method also provided more creativity support than \chat. 
In Exploration, participants reported more effective exploration with \method (M=6.50, std=0.52) compared to \chat (M=3.33, std=1.37), confirmed by post-hoc tests indicating a significant difference between the two (\wilcoxon{0.000}{<}{0.05}). 
This suggests that \method allowed users to explore a wider range of design possibilities than typical prompting.  
Participants also echoed that \textit{``the multiple automatically generated options made it easy to see different directions''} (p5). Others highlighted that seeing diverse candidates side by side \textit{``felt like a brainstorming session''} (p3).
In Expressiveness, \method (M=5.42, std=1.16) again outperformed \chat (M=3.42, std=1.51), confirmed by \wilcoxon{4.0}{<}{0.05}. 
This is positive; while participants were free to express ideas in \chat, many did not feel that their input was translated faithfully into the outputs. 
Several noted that their text prompts were often \textit{``misunderstood''} or `\textit{`only partially reflected''} in the results. 
This is caused by details that are not easily expressed in plain-text prompts. 
One participant mentioned that \textit{``I kept typing longer descriptions, but if I missed something, like the header style, the system would surely miss that detail.''} (p2). 
In contrast, \method gave them finer control over specific parts of the design while auto-completing other aspects of the design, making the outputs feel more like an extension of their intent.  
Finally, examining ``Result worth Effort,'' \method (M=6.42, std=0.51) is higher than \chat (M=5.25, std=0.97; \wilcoxon{0.0}{<}{0.05}), highlighting again the advantage of \method.
While the aforementioned findings highlight the perceived benefits of \method during webpage replication, whether these benefits extend to open-ended creative tasks remains to be investigated.

\textbf{\method reduced the number of iterations without increasing per-iteration time compared to Manual Chat.}
Since iterations involve different amounts of user effort and computational resources across conditions, we further analyzed the time spent and model calls per iteration.
On average, participants spent 195 s (std=26 s) per iteration with Manual Chat, 43 s (std=3 s) with AutoGraph, and 178 s (std=21 s) with CoGraph.
Manual Chat required one Gemini call per iteration, whereas AutoGraph required an average of 7.49 Gemini calls and 22.16 GPT-4o calls, and CoGraph required 7.68 Gemini calls and 26.60 GPT-4o calls.
Despite the additional model calls, parallel webpage generation helped limit generation latency, with an average generation time of 27.17 s across conditions.
These results highlight a trade-off between interaction efficiency and computational resources: CoGraph required fewer iterations with a comparable average per-iteration time to Manual Chat, albeit at the expense of additional model calls.

\subsection{Findings}

Overall, our user study demonstrates the benefits of combining structured prompts with human-LLM co-optimization in webpage replication.
Participants using \method reached satisfactory outcomes in fewer iterations than with both baselines, without increasing the average time per iteration compared to \chat, albeit at the expense of additional computational resources.
The visual fidelity analysis further showed that these fewer iterations did not come at the expense of visual fidelity.
The interaction analysis and participant feedback illustrate how structured prompts supported localized refinement, preservation of satisfactory decisions, and human guidance alongside automated exploration.
Compared to \EAonly, participants reported higher mental demand but also higher perceived task performance.
Furthermore, participants reported better support for exploring alternatives and expressing their design intent compared to both baselines.
Together, these findings highlight the benefits and trade-offs of integrating direct human manipulation with automated exploration of structured prompts.

%% file: tex/7-discussion.tex
\begin{figure*}[h!]
  \centering
  \includegraphics[width=1\textwidth]{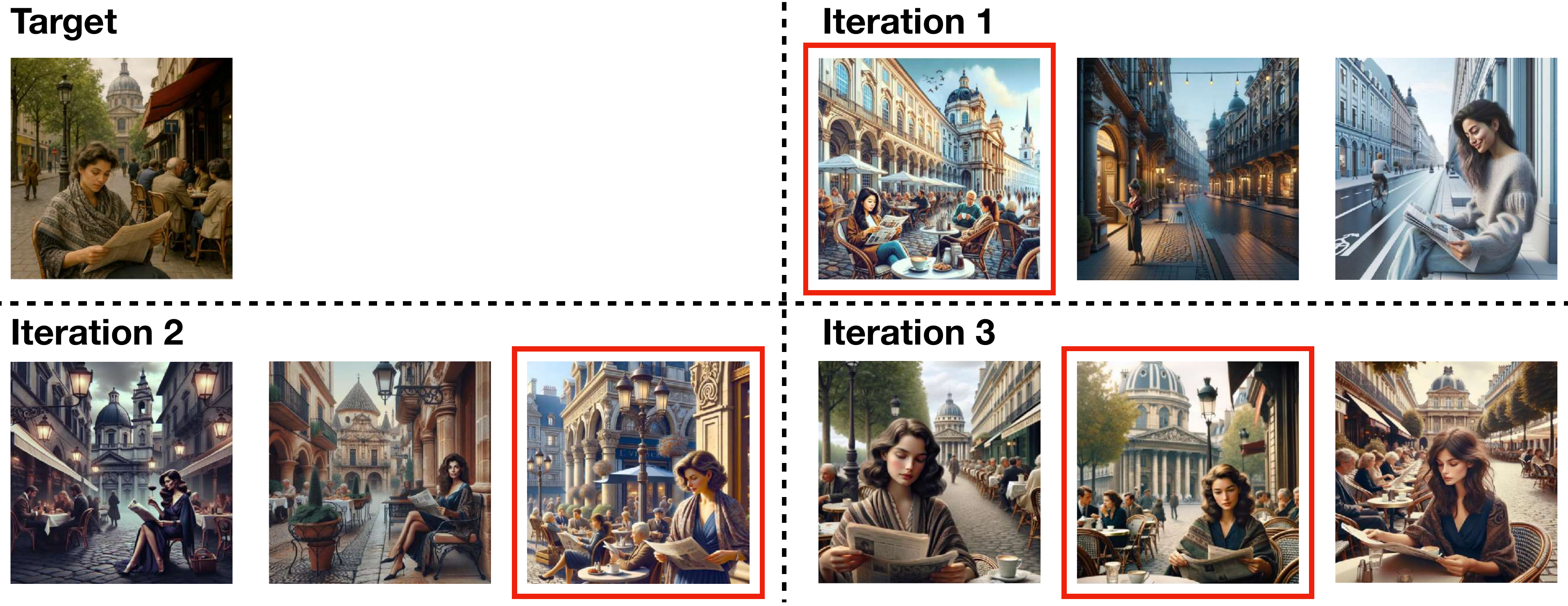}
  \caption{Example generated images using \method during the first three iterations. The red frame indicated the participant's choice. We showed that a generated results gradually converged toward the target over iterations. 
    }
    \Description{A reference image of a woman reading a newspaper on a European-style street, alongside three iterations of generated image candidates. Red outlines indicate the participant's selections. The selected images progressively approach the reference in composition, architectural details, and visual style.}
  \label{fig:example-image}
\end{figure*}

\section{Demonstrated Use Cases}
\label{sec:additional}

To illustrate the applicability of \method to other generative tasks, we demonstrate two additional use cases: image generation (a representative result is shown in Figure~\ref{fig:example-image}) and video generation.
For image generation, we illustrate how users can refine aesthetic styles, character details, and object composition through GoTs.
For video generation, we illustrate how users can specify and refine character motions and camera movements.
These use cases demonstrate the technical applicability of \method across different generative modalities, rather than empirically validate its effectiveness beyond webpage generation.
Further details are presented in Appendix D and Appendix E, respectively.

\section{Discussion}
\label{sec:discussion}
In this paper, we introduced a new way of interacting with generative models by combining structured prompts with a co-optimization process that integrates LLM-based EA and human edits.
Our user study on webpage replication demonstrated the benefits of this workflow in reducing the number of iterations and supporting participants in exploring alternatives and expressing their design intent.
Our additional use cases illustrate the technical applicability of this workflow to image and video generation.

\textbf{A key strength of \method lies in its applicability across generative tasks.}
Since the framework operates at the prompt level, it is not tied to a particular generative model.
However, whether the benefits observed in our webpage-replication study extend to other modalities and open-ended generative tasks remains to be investigated.
Future work should investigate how well the framework scales to more domain-specific tasks, such as multi-modal content creation, collaborative design scenarios, or professional workflows where demands of specific aspects are higher.  
Another important direction is to develop more advanced approaches for generating GoTs. 
A promising direction is to leverage self-reflective LLMs that not only generate nodes and dependencies but also justify or critique them, producing GoTs that are more interpretable and easier for users to edit. 
Another direction is to train or fine-tune LLMs specifically for GoT generation, where the model learns from large collections of human–AI interaction. 
Such a model could acquire inductive biases about common structures, dependencies, and variation patterns, allowing it to propose GoTs that are both more coherent and more aligned with user editing. 

\textbf{Future work should also explore enabling more advanced interactions on the Canvas interface.} 
In our current system, the interaction remains relatively basic. 
Future versions of the Canvas could support richer editing operations such as copy, paste, cut, or even manual crossover between selected subtrees, giving users greater control over structural manipulation. 
Moreover, identifying which parts of a GoT need attention currently requires users to read through the graph in detail, which can be tedious for larger structures. 
A promising improvement is to allow direct pointing interactions: for example, users could simply hover or place the cursor over a part of the generated output they wish to change, and the corresponding node(s) in the GoT would be automatically highlighted. 
Such bidirectional linking between output and structure would make it easier to locate, interpret, and edit the relevant parts of the graph, thereby reducing cognitive overhead and streamlining the co-optimization process.  

\textbf{Scalability to complex tasks is a key consideration for CoGraph.} Importantly, the need for structured representations such as GoTs becomes most clear when tasks involve many interdependent aspects, where flat, sequential prompts, or prompt templates quickly become difficult to manage relationships between sub-goals. 
In contrast, CoGraph and its canvas make these dependencies explicit, enabling users to decompose and iteratively refine different aspects of the task. 
At the same time, larger graphs introduce challenges, including increased cognitive load, visual clutter, and a growing search space for evolutionary variation. In practice, however, users tend to operate on localized regions of the graph while preserving others, which helps mitigate these issues.
Future work may explore more advanced interactions to better support navigating and manipulating large GoTs, such as progressive disclosure, semantic zooming, and automated graph summarization.

\textbf{Our evaluation highlights several trade-offs and limitations.}
While \method required fewer iterations to reach satisfactory outcomes, it incurred additional computational costs due to GoT optimization and parallel generation.
Although we quantified the number of model calls, we did not directly measure token consumption or monetary costs.
Furthermore, our study evaluated the combined contributions of structured prompts, direct human manipulation, and automated exploration rather than isolating their individual effects.
Future work could investigate these individual contributions and compare the workflows under matched computational budgets.

\textbf{Finally, our \method can be enhanced by integrating with experience accumulated across tasks and users for future tasks.} 
Each final GoT not only represents a solution but also encodes how users decompose and resolve complex goals. 
By storing these GoTs, the system could learn reusable patterns that serve as templates or strong initializations for new tasks. 
For example, a user designing a new webpage could start from a GoT derived from their past projects, while another user might benefit from GoTs previously created for structurally similar tasks by others. 
Over time, such a repository would allow the system to identify families of common structures and automatically propose contextually relevant starting points. This capability would reduce cold-start overhead and further personalize the co-optimization process.

%% file: tex/8-conclusion.tex
\section{Conclusion}

We introduced \method, a workflow and method for human-LLM co-optimization of structured prompts in the form of GoT. By combining evolutionary search with direct human edits, \method enables users to externalize intent, refine critical decisions, and explore broader design spaces than plain-text prompting or automated evolution alone. Our study on webpage generation shows improvements in efficiency, perceived performance, and creative exploration.
More broadly, our work points to a new workflow for human-AI collaboration in generative tasks: optimizing structured prompts for real-world, open-ended generative tasks. 
Humans acts as an active co-designers who shape structure and intent, while AI extends beyond output generation to also managing the prompts that guide it. 
Together, they collaborate in exploration, control, and refinement.
Future work may extend this approach to richer domains, improve GoT generation and interaction, and leverage accumulated GoTs to accelerate new tasks. 
Overall, \method shows how structured representations and co-optimization can make generative models more adaptable and collaborative partners.

%% file: tex/x_appendix.tex
\section{Meta-Prompts in \method }
\label{appendix:meta-prompts}
We present the meta-prompts used in \method in different steps in a HTML generation task.
We first provide the system prompts that are used across most GoT operations in \autoref{sec:system_prompt1} and \autoref{sec:system_prompt2}. 
Then, we provide the meta-prompts for initial GoT construction in \autoref{sec:initial_got_prompt}, the meta-prompts for initial prompt variations in \autoref{sec:initial_variant_prompt}, and all the meta-prompts for steering LLM-based EA operations in \autoref{sec:mutate_prompt}.

\subsection{GoT System Prompt}
\label{sec:system_prompt1}
Below is the system prompt to support general GoT generation and optimization.
It is appended to every GoT-related actions, especially the ones performed by the Initial GoT Generator and the LLM-based EA. 

\begin{lstlisting}
You are an AI specialized in creating and editing Graphs-of-Thoughts(GoT). Your primary responsibility is to construct and update a graph structure.

In a GoT, each node contains a thought(high level idea) and a decision (concrete details), while edges represent dependency relationships. Child nodes break down the parent node into more specific subfields.

In your modifications:
- Do not repeat existing nodes 
- Do not contradict other nodes
- Stay aligned with the overall graph structure
\end{lstlisting}

\subsection{Node Dependency Context}
\label{sec:system_prompt2}
In GoT generation and modification, we provide the node dependency, including both of the parent-to-child and between-sibling relationships. 
The below meta-prompt specifies such node dependency, and it is appended to every operation whenever nodes are created and modified, such as modify, split, add, crossover, etc.

\begin{lstlisting}
1. The following nodes influence this current node:
- Parent thoughts and decisions (hierarchical dependencies)
- Sibling thoughts and decisions (same-level dependencies)
Base your modification of GoT on these dependencies and maintain consistency with them.

2.Dependencies: {dependency_info}

\end{lstlisting}

\subsection{Meta-Prompts for Initial GoT Construction}
\label{sec:initial_got_prompt}

For the initial GoT construction, we adopt a stepwise procedure. 
The process consists of two main phases: first, the Initial GoT Generator constructs the high-level \textit{thoughts} and the overall topology; second, it fills in the low-level \textit{decisions} for all nodes. 
Below, we present the meta-prompt used for generating the initial nodes, edges (dependencies), and their corresponding \textit{thoughts}. 
This meta-prompt is applied incrementally, level by level.

\begin{lstlisting}
1. Current Node Context
-Node ID: {node_id}
-Thought: {thought}

2. Child node and edge Generation 
-Generate {min_children} to {max_children} child nodes. 
-Consider the parent and sibling thoughts this node depends on.
-Ananlysis the logical dependency between child nodes.

3. Output Format
<n= {min_children} to {max_children}> children nodes:
Child: {{node_id}}.1 (thought: <less than {word_limit} words>)
Child: {{node_id}}.2 (thought: <less than {word_limit} words>)
...
Child: {{node_id}}.n  (thought: <less than {word_limit} words>)
Dependencies between child nodes:
Dependency: {{node_id}}.i -> {{node_id}}.j, Reasoning: <Less than {reasoning_limit} words>
...
Dependency: {{node_id}}.k -> {{node_id}}.m, Reasoning: <Less than {reasoning_limit} words>

\end{lstlisting}

After the initial topology and the \textit{thoughts} are created, we employ an extra dependency check after all nodes at the same level has consistent logic and dependencies between. 

\begin{lstlisting}
1. Below are nodes at the same level: {node_info}

2. Task:
-Analyze dependencies between these same-level node.
-Focus on nodes that differ only in their last two ID numbers. 
-Identify logical relationships and sequential dependencies.

3.Output Format:**\n"
Dependency D1.a.i -> D1.b.j, Reasoning: <Less than {reasoning_limit} words>
...
Dependency D1.c.m -> D1.d.n, Reasoning: <Less than {reasoning_limit} words>
\end{lstlisting}

After the \textit{thoughts} of the nodes are generated and the dependencies are checked, we use the following meta-prompt to guide the Initial GoT Generator to fill in the \textit{decision} for all nodes.

\begin{lstlisting}
1. Current Node Context
-Node ID: {node_id}
-Thought: {thought}

2. Decision Making Task
- Create a decision for this node 
- Make your decision general enough for further child decisions, but specific enough for same-level nodes, Example: For 'decide on page style',  decision could be 'use a modern minimalist look'
- Consider the parent and sibling decisions this node depends on.
- Explain how your decision relates to those dependencies.

3. Output Format (use exactly this structure)
Decision: {{node_id}} (decision: <less than {word_limit} words>)
reasoning: <How this decision relates to parent and sibling contents, less than {reasoning_limit} words>
 
\end{lstlisting}

\subsection{Meta-Prompts for Initial Variation}
\label{sec:initial_variant_prompt}
Below is the meta-prompt for generating the initial variants.

\begin{lstlisting}
1. Input Graph Structure
Below is a JSON representing a Graph of Thought structure: {input_graph}

2.Variation Requirements
-Create {variant_num} distinct and creative variations
-Explore different possibilities while maintaining structure
-Keep graph logic intact but vary decision contents meaningfully
     -preserve node D1 thought exactly as given (user's original input)
     -modify all other thoughts, decisions, and dependencies
     -ensure each variation covers main aspects of the D1 prompt
     -maintain reasonable, coherent alignment with original format.

3. Output Format
variant1
<full JSON object>
...
variant{variant_num}
<full JSON object>
\end{lstlisting}

\subsection{Meta-Prompts for LLM-based EA Mutation and Crossover}
\label{sec:mutate_prompt}
Here is the meta-prompt for Add operation: 

\begin{lstlisting}
1.Parent Context
Parent decision: {parent_info}
Existing Sibling: {sibling_info}

2. Task
Generate a new child node that is unique from existing siblings.
Make it complement but not duplicate the sibling decisions

3. Output Format
Child: {{parent_id}}.X (thought: <less than {word_limit} words>, decision: <less than {word_limit} words>
Where X is a number different from existing siblings.
Reasoning: <How this child complements parent and sibling contents, less than {reasoning_limit} words>
\end{lstlisting}

Here is the meta-prompt for Split operation: 

\begin{lstlisting}
1. Current Node Context
Node {node_id}: {info}
    
2. Task
Generate {min_children} to {max_children} child nodes
Each child should represent a unique aspect of the parent decision
- First determine dependencies among the children, then create decisions
- Make decisions detailed and specific for implementation

3. Output Format
 <n= {min_children} to {max_children}> children decisions:
Child: {{node_id}}.1 (thought: {word_limit} words>, decision: <detailed, less than {word_limit} words>)
Child: {{node_id}}.2 (thought: {word_limit} words>, decision: <detailed, less than {word_limit} words>)
Child: {{node_id}}.n (thought: {word_limit} words>, decision: <detailed, less than {word_limit} words>)
Dependencies between children:
Dependency: {{node_id}}.i -> {{node_id}}.j, Reasoning: <Less than {reasoning_limit} words>
...
Dependency: {{node_id}}.k -> {{node_id}}.m, Reasoning: <Less than {reasoning_limit} words>
\end{lstlisting}

Here is the meta-prompt for Modify operation: 

\begin{lstlisting}
Previous Decision Context: Previous decision: {existing_decision}
Generate a new decision that differs from the previous one while remaining valid and relevant.
\end{lstlisting}

Here is the meta-prompt for Crossover operation: 

\begin{lstlisting}
1. Input Graphs
Below are two Graph of Thought structures
Graph 1:{graph1}
Graph 2:{graph2}

2. Task
-Analyze both graphs and select a node pairs for beneficial swapping
-The pair contains one node from each graph at the same level.

3. Selection Criteria
-Do not swap the root node D1
-Nodes must be at the same level in their respective graphs
-Swap should create more coherent and logical combination
-Avoid any repetition or contradiction after swapping
-Selected nodes should have similar roles or purposes
-Maintain overall structure and dependencies

4. Output Format
g1, <node_id1>, g2, <node_id2>\n"
Reasoning: <Why these nodes were selected and how swap improves combination, less than {reasoning_limit} words>
\end{lstlisting}

\subsection{Meta Prompt for HTML Generation}

The following is the meta-prompt used for HTML generation.

\begin{lstlisting}
You are an expert HTML developer tasked with generating complete web pages based on structured decision graphs.
    
1. Your Role:
- Generate high-quality HTML code that implements all nodes' context from the provided Graph of Thought\n"
- Create complete, functional web pages with embedded CSS styling
- Ensure every node context is properly reflected in the final implementation\n\n"
    
2. Critical Requirements:
- Complete Implementation: Implement all nodes thoughts and decisions - do not skip any requirements
- Media Placeholder: Since you cannot generate real images/videos, use appropriately sized placeholders
    
3.  Output Format:
- Generate complete HTML with embedded CSS styling
- Include comments explaining how each decision node is reflected in the code

\end{lstlisting}

\clearpage

\section{Target Webpages and the Complexity Analysis}

\subsection{Example Webpages}
Here, we provide one webpage per category. 

\label{appendix:webpages}
\begin{figure*}[h]
  \centering
  \includegraphics[width=0.8\linewidth]{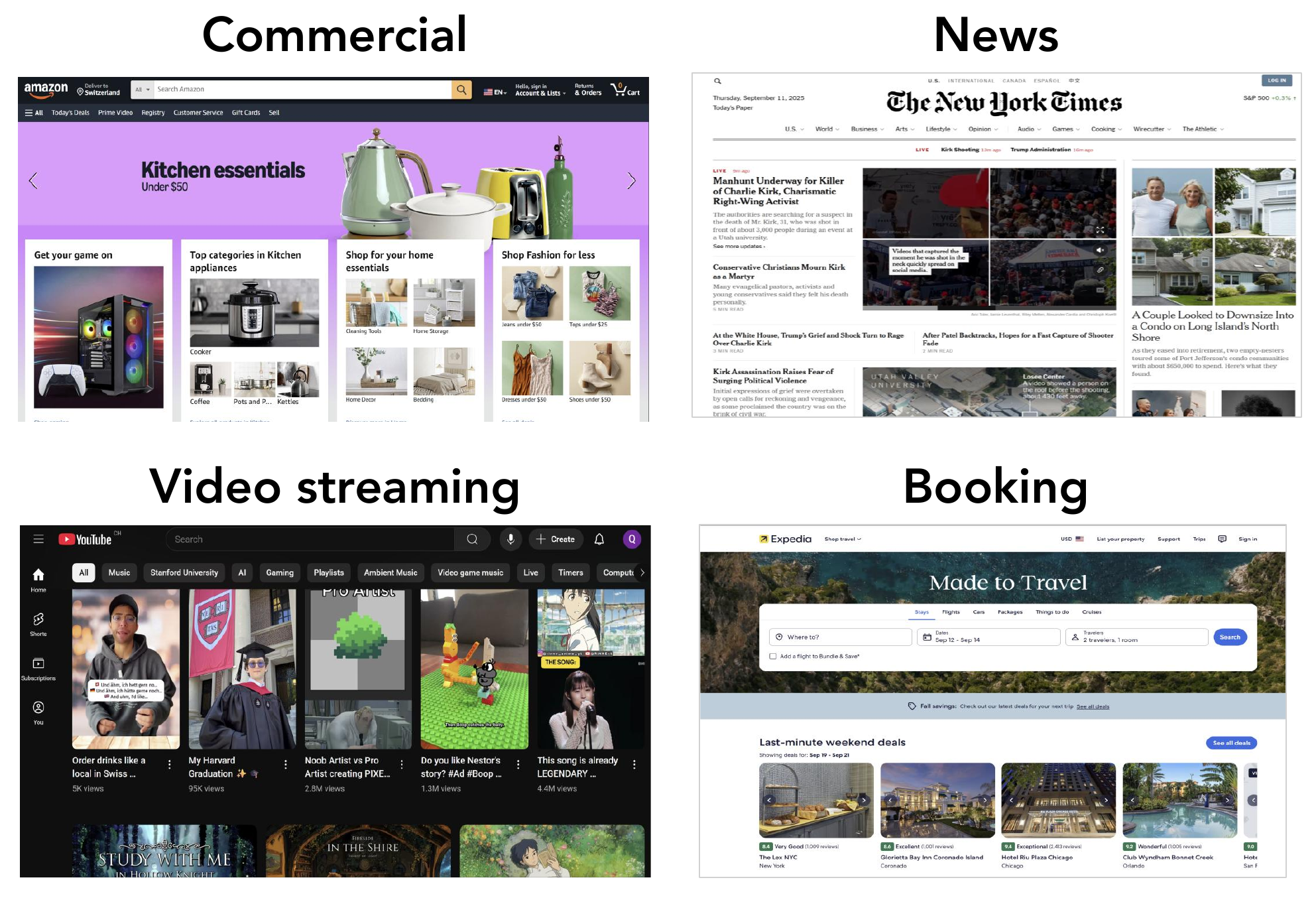}
  \caption{The example webpages from all categories.}
  \Description{Four example webpage screenshots arranged in a two-by-two grid, representing commercial, news, video streaming, and booking websites. Each category exhibits a different arrangement of textual content, images, and interactive elements.}
  \label{fig:webpages}
\end{figure*}

\subsection{Analysis of the Design Complexity across Webpage Types}
\label{appendix:complexity-analysis}
Commercial webpages averaged a DOM count of 3,216 (range: 2,149 – 4,176) and 45.5 visual items (range: 36 – 51). News webpages averaged 2,709 DOM nodes (range: 1,321 – 4,193) and 49.3 visual items (range: 47–52). Video streaming webpages averaged 3,815 DOM nodes (range: 2,521–5,283) and 54.8 visual items (range: 52 – 57). Travel booking webpages averaged 3,382 DOM nodes (range: 2,400 – 4,985) and 50 visual items (range: 37–70).  

This analysis shows that the four categories of webpages share similar design complexity.

\section{Example Outcomes of Webpage Generation}
\label{appendix:web-examples}

\begin{figure*}[h]
  \centering
  \includegraphics[width=\linewidth]{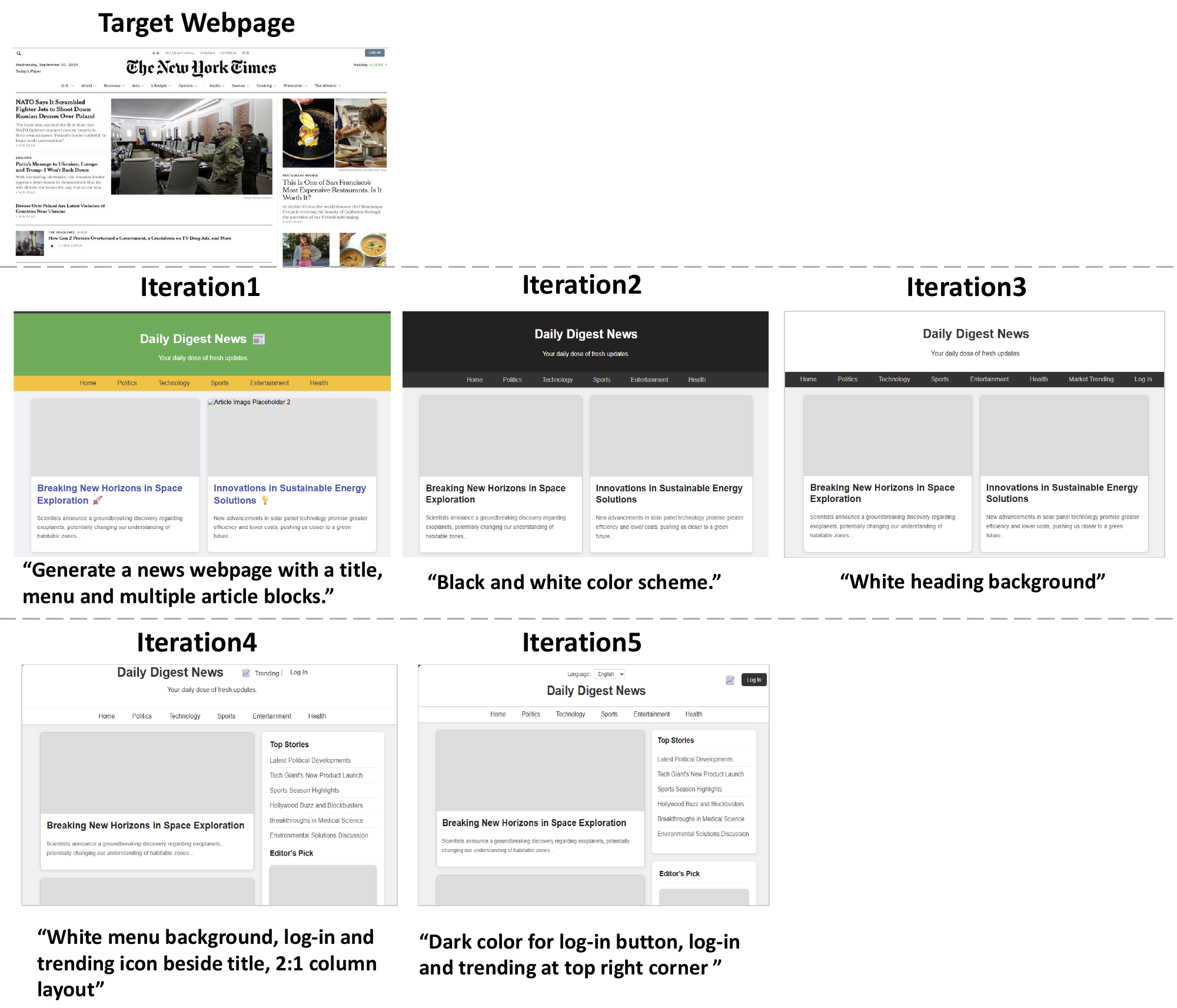}
  \caption{Example outcomes generated with \chat from a participant’s session. The target webpage is shown at the top left. Across iterations, the generated webpages gradually improve as the participant refines their prompts (shown beneath each output). The system retains all prior conversation and intermediate outputs as context, mirroring a realistic interaction experience with LLMs.
    }
    \Description{A reference news webpage followed by five webpages generated through successive plain-text prompts. The prompts beneath each output describe adjustments to the color scheme, header, column layout, and interface elements. The generated webpages gradually approach the reference design.}
  \label{fig:html_chat}
\end{figure*}

\begin{figure*}[h]
  \centering
  \includegraphics[width=\linewidth]{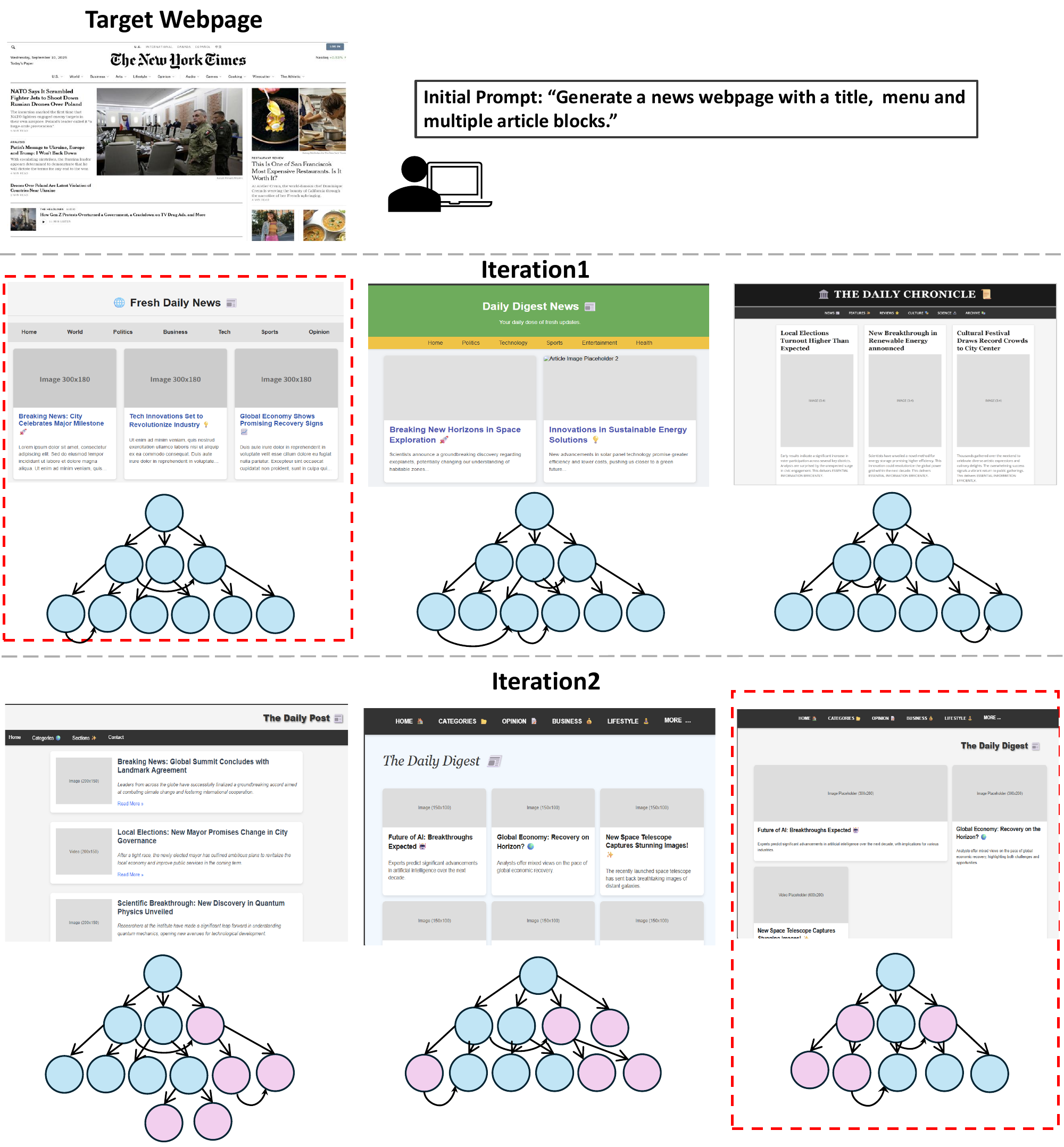}
  \caption{Generative outcomes with \EAonly from the first two iterations of a participant’s session. The target webpage is shown at the top left. In Round 1, \EAonly generates a population of candidate GoTs and their corresponding webpages; the participant selects a preferred design (highlighted in red). In Round 2, the selected GoT evolves into new variations, with newly added and modified nodes marked in pink. Unlike \methodnospace (example outcomes presented in \autoref{fig:html_evo}), however, \EAonly fails to converge effectively toward the target, as it lacks the guidance of active human edits.
    }
    \Description{A reference news webpage and two iterations of AutoGraph candidates. Each generated webpage is accompanied by its corresponding graph. Red dashed outlines indicate selected candidates, and pink nodes indicate newly added or modified nodes during automated evolution.}
  \label{fig:auto}
\end{figure*}

\begin{figure*}[h!]
  \centering
  \includegraphics[width=\linewidth]{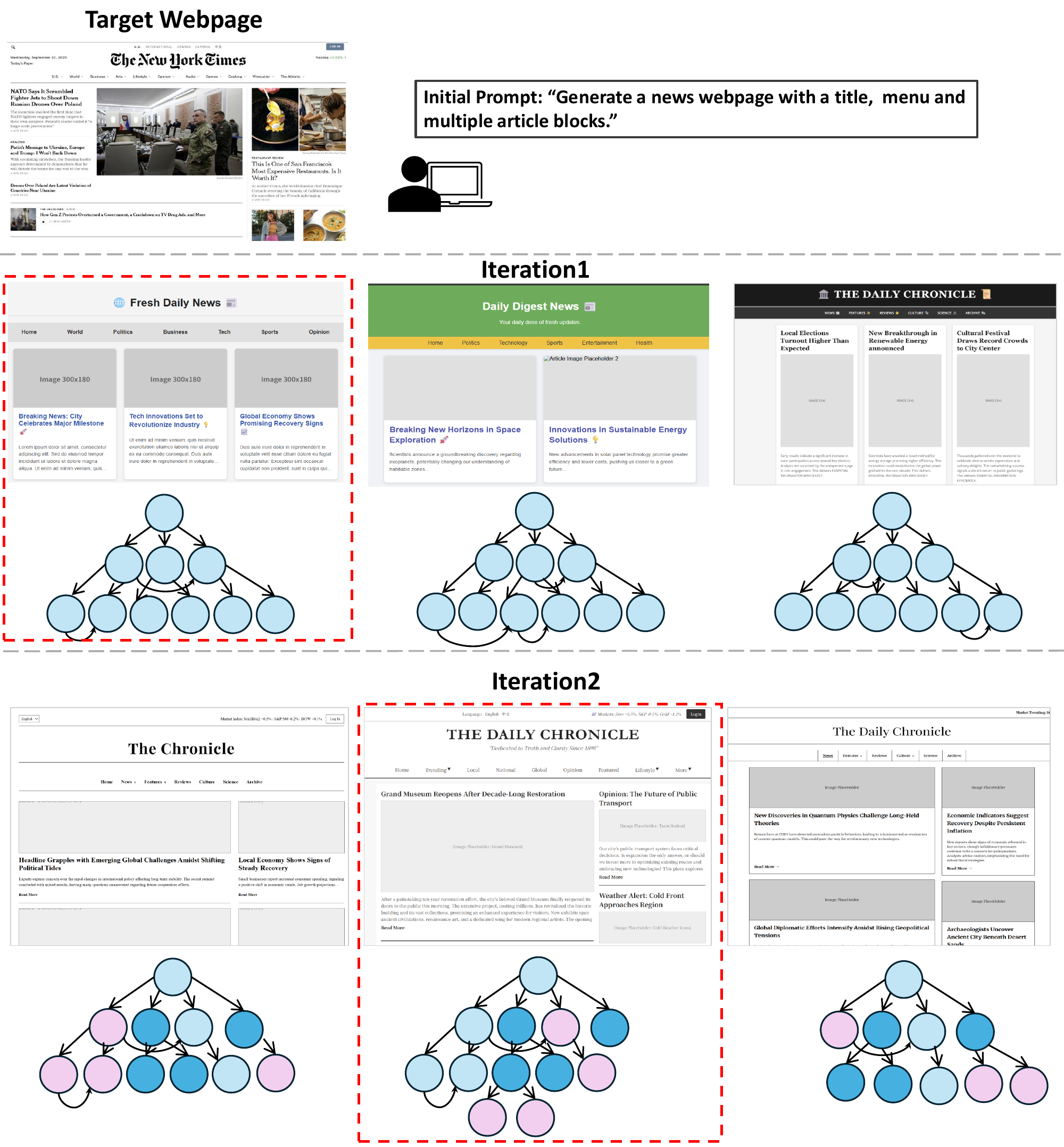}
  \caption{Example outcomes from \method during the first two iterations of a participant’s session. The target webpage is at the top left. In Round 1, \method generates a population of candidate GoTs and their corresponding webpages; the participant selects a preferred design (highlighted in red), optionally edits the GoT or pins the nodes that they would like to remain in the next iterations (marked in dark blue). In Round 2, the edited GoT evolves into new variations, producing refined webpage designs. Pink nodes mark the newly generated or edited nodes via variation operations. Compared to \EAonly (\autoref{fig:auto}), \method is guided by the human edits; the outcomes in the second iterations have generally converged toward the target webpage in their layouts and visual styles. 
    }
    \Description{A reference news webpage and two iterations of CoGraph candidates with their corresponding graphs. Red dashed outlines indicate selected candidates, dark blue nodes indicate pinned nodes, and pink nodes indicate changes introduced through evolutionary operations. The second iteration presents layouts and visual styles closer to the reference webpage.}
  \label{fig:html_evo}
\end{figure*}

We present parts of the generative outcomes from a participants' data by using \method in \autoref{fig:html_evo}, by using \chat in \autoref{fig:html_chat}, and by using \EAonly in \autoref{fig:auto}.

\clearpage

\section{Demonstration: \method for Image Generation} 
\label{appendix:image}

To further demonstrate the applicability of \method, we applied it to a task beyond HTML webpage generation: image generation. 
Image generation is a well-established domain for evaluating prompt-based interaction, making it a suitable case for testing \method in a different modality. 
The goal of this demonstration was to illustrate how the interaction mechanisms of \method can be applied to another generative task that requires fine edits into details.
To this end, we asked a participant to replicate given target images using the same image generation model (\textit{DALL·E 3}) under two workflows: (1) our \method through the implemented Canvas, and (2) plain-text prompting through API.

\subsection{Generating Target Images} 
We first created target images for the replication task. 
Each target was designed to include multiple objects arranged in a specific composition with a clear visual style; these are typical characteristics of realistic photos and general images. 
These requirements also ensure comparable difficulty across target images. 
To generate these targets, we asked an LLM (\textit{ChatGPT-5}) to produce three prompts for image generation, each specifying at least three random objects, their spatial arrangement, and an overall visual style. 
These prompts were then fed into a separate image generation model (\textit{Stable Diffusion}\footnote{\url{https://stablediffusionweb.com/app/image-generator}}) to create three target images. 
The participant was not informed of these original prompts for generating the target images. 

Note, the target images were generated with a different model (\textit{Stable Diffusion}) than the one later used by participants (\textit{DALL·E 3}). 
This separation ensures that the replication task evaluates how well participants can approximate a visual reference, rather than reproducing artifacts from the same generation pipeline.
The resulting target images served as references for participants in both workflows.

\subsection{Results}

Three iterations were given to the participant for both workflows, and we present the detailed outputs across iterations for all three target images. 
Importantly, when using the \method, three iterations are sufficient to reach satisfactory outputs for all targets. 

\begin{figure*}[h!]
  \centering
  \includegraphics[width=\linewidth]{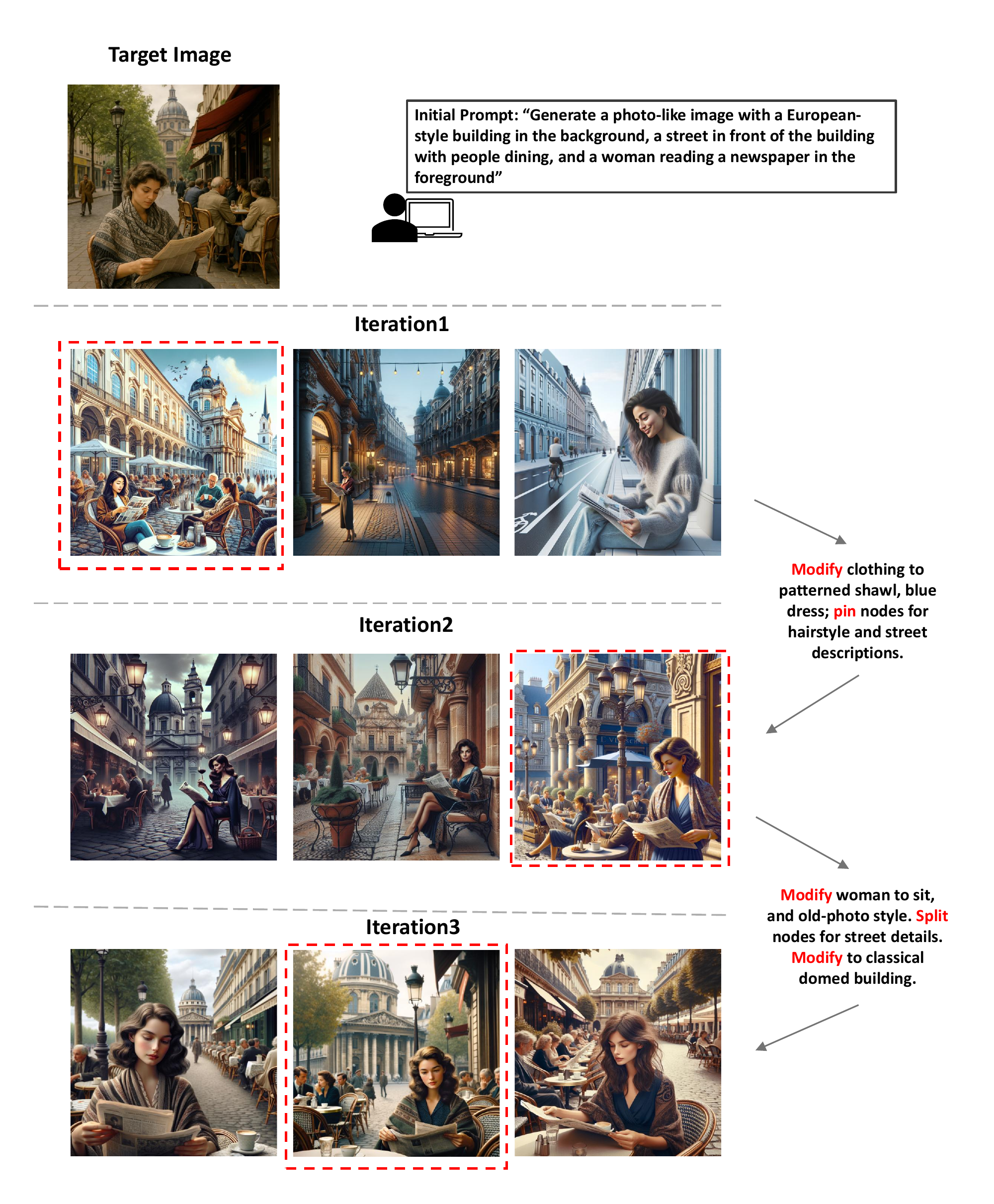}
  \caption{Results of \method for the first target image across iterations. The red boxes mark the candidates selected by the participant for further editing. On the right, we summarize the participant’s manual GoT edits at each iteration. Since the actual changes affect many nodes, only a high-level overview is provided here. Texts in \red{red} indicate the node-level operations.
    }
    \Description{A reference image depicting a woman reading a newspaper on a European-style street, followed by three iterations of CoGraph image candidates. Red dashed outlines mark selected images. Annotations describe graph edits to clothing, hairstyle, posture, architectural details, and visual style.}
  \label{fig:1st_got}
\end{figure*}

\begin{figure*}[h!]
  \centering
  \includegraphics[width=\linewidth]{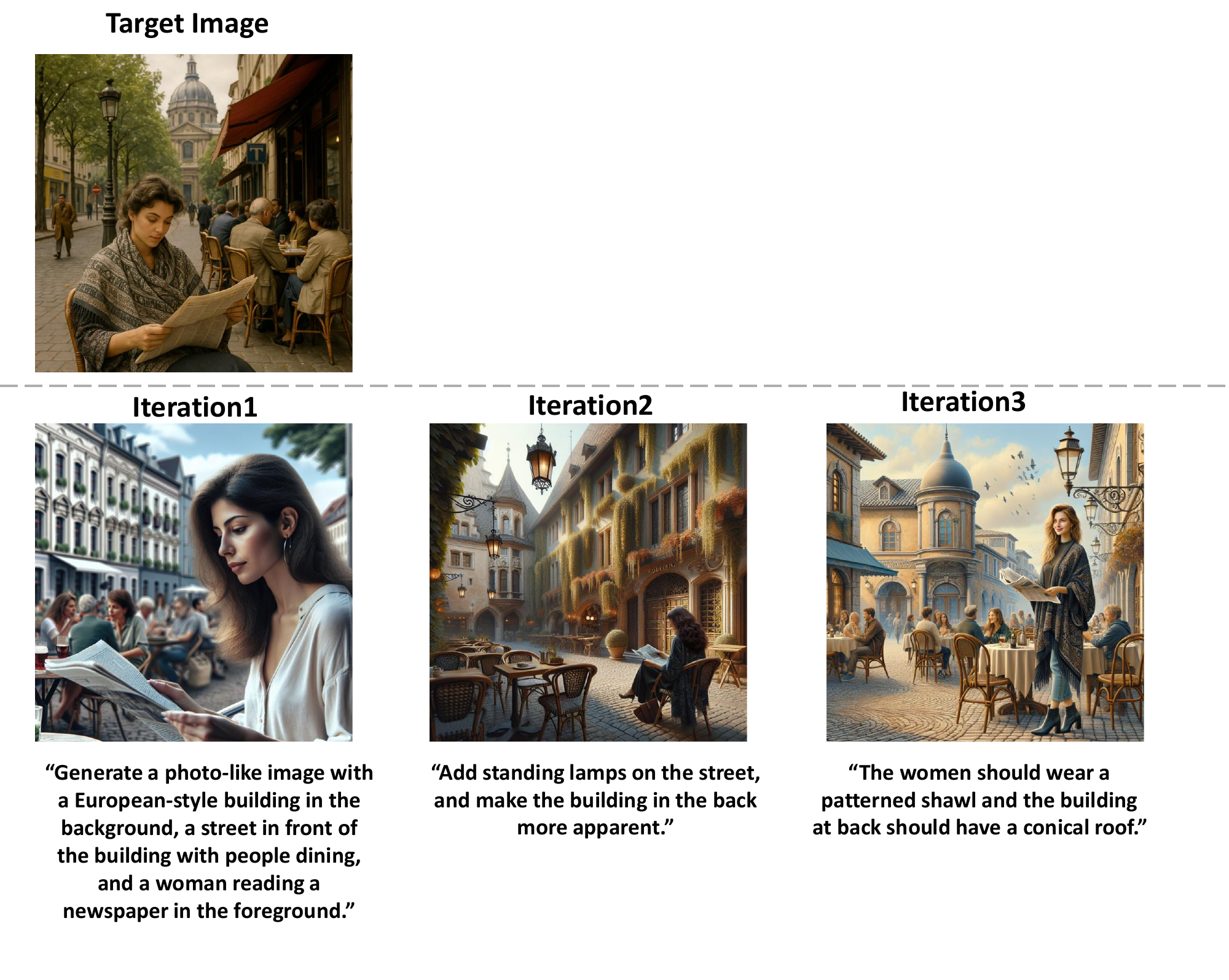}
  \caption{Generated images with their corresponding plain-text prompts across iterations for the first target.
    }
    \Description{A reference image of a woman reading a newspaper on a European-style street and three images generated using successive plain-text prompts. The prompts refine street lamps, clothing, and building details, while differences in composition and visual style remain visible.}
  \label{fig:1st_text}
\end{figure*}

\textbf{The first target image:} \autoref{fig:1st_got} shows the first target image alongside the candidate images generated by \method. 
For comparison, \autoref{fig:1st_text} presents the outputs from three iterations using plain-text prompts for the same target. 
By the third iteration, \method produces images that are clearly more aligned with the target, both in overall composition (e.g., placement of the tree, building, and woman) and in finer details, such as the woman’s posture. 
In contrast, plain-text prompting leaves the composition misaligned even after three iterations, and the woman's posture remains inconsistent with the target. 
This reflects our user study findings: humans using plain-text prompts tend to focus on local adjustments and incremental refinements, whereas \method's unique strength lies in providing a holistic view of all aspects in a structured form, enabling finer-grained control and more efficient convergence toward the target.

\begin{figure*}[h!]
  \centering
  \includegraphics[width=\linewidth]{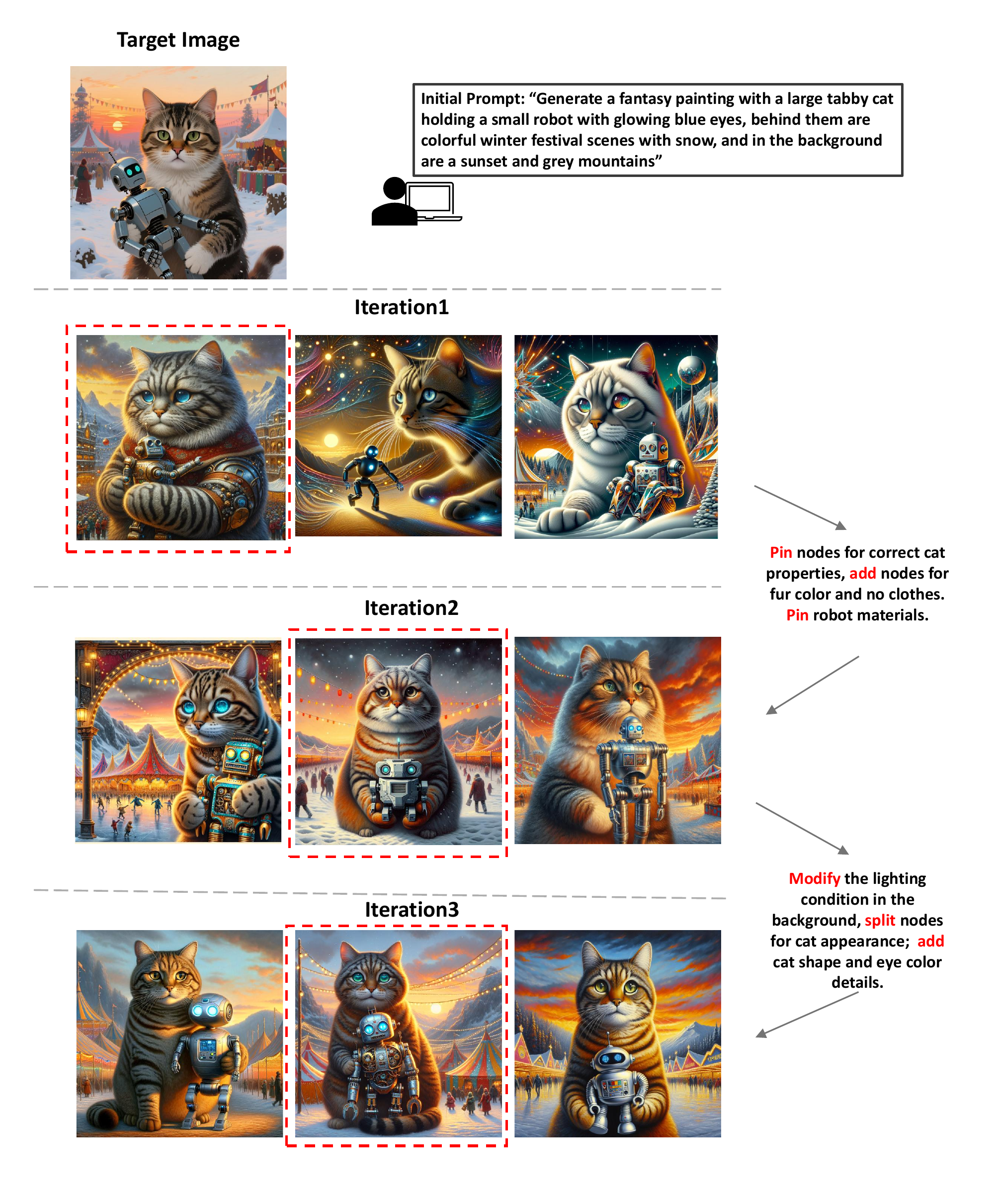}
  \caption{Results of \method for the second target image across iterations. The \red{red} boxes mark the candidates selected by the participant. On the right, we summarize the participant's manual GoT edits at each iteration. Texts in \red{red} indicate the node-level operations.
    }
    \Description{A reference image of a tabby cat holding a small robot at a snowy festival, followed by three iterations of CoGraph image candidates. Red dashed outlines indicate selected images. Annotations describe graph edits concerning the cat's appearance, robot materials, and background lighting.}
  \label{fig:2nd_got}
\end{figure*}

\begin{figure*}[h!]
  \centering
  \includegraphics[width=\linewidth]{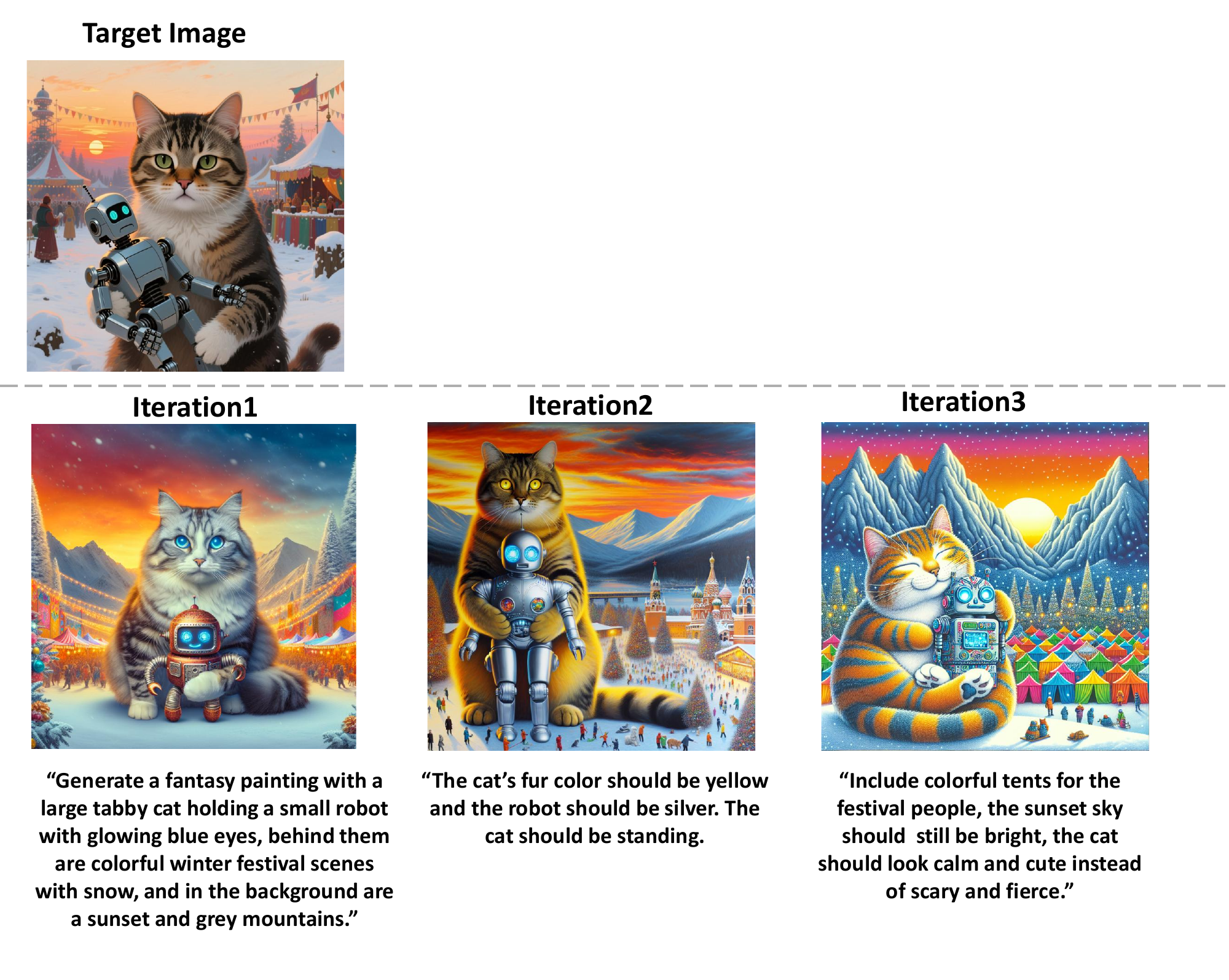}
  \caption{Generated images with their corresponding plain-text prompts across iterations for the second target.
    }
    \Description{A reference image of a tabby cat holding a small robot at a snowy festival and three images generated using successive plain-text prompts. The prompts refine the cat, robot, festival tents, and sunset, while the generated images exhibit changes in composition and visual style across iterations.}
  \label{fig:2nd_text}
\end{figure*}

\textbf{The second target image:} \autoref{fig:2nd_got} presents the second target alongside the candidate images generated by \method across iterations, while \autoref{fig:2nd_text} shows the outputs from three iterations using plain-text prompts. 
With \method, the images converged toward the target more efficiently, achieving closer alignment in both visual style and composition after two to three iterations. 
In contrast, plain-text prompting produced unstable results, with the visual style shifting drastically between the second and third iterations. 
This is expected: with plain-text prompts, humans often address only the detail requiring correction while leaving other aspects unconstrained. 
As shown in the results, when the participant attempted to refine details of the cat between iterations, the overall visual style was overwritten, producing an image even further from the target.

\begin{figure*}[h!]
  \centering
  \includegraphics[width=\linewidth]{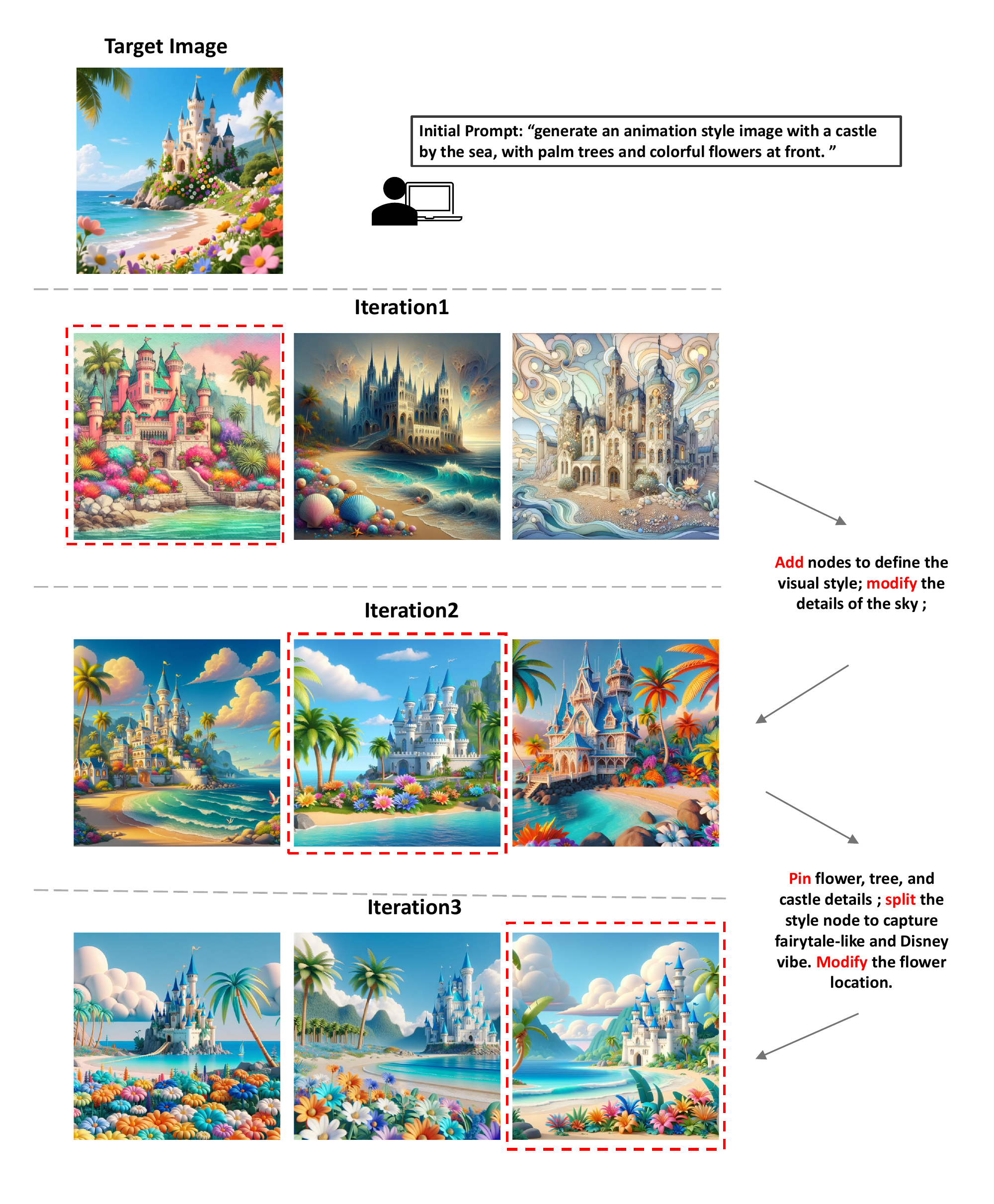}
  \caption{Results of \method for the third target image across iterations. The \red{red} boxes mark the candidates selected by the participant. On the right, we summarize the participant's manual GoT edits at each iteration. Texts in \red{red} indicate the node-level operations.
    }
    \Description{A reference image of a seaside castle surrounded by palm trees and colorful flowers, followed by three iterations of CoGraph image candidates. Red dashed outlines indicate selected images. Annotations describe graph edits and pinning operations concerning visual style, sky, vegetation, castle details, and flower placement.}
  \label{fig:3rd_got}
\end{figure*}

\begin{figure*}[h!]
  \centering
  \includegraphics[width=\linewidth]{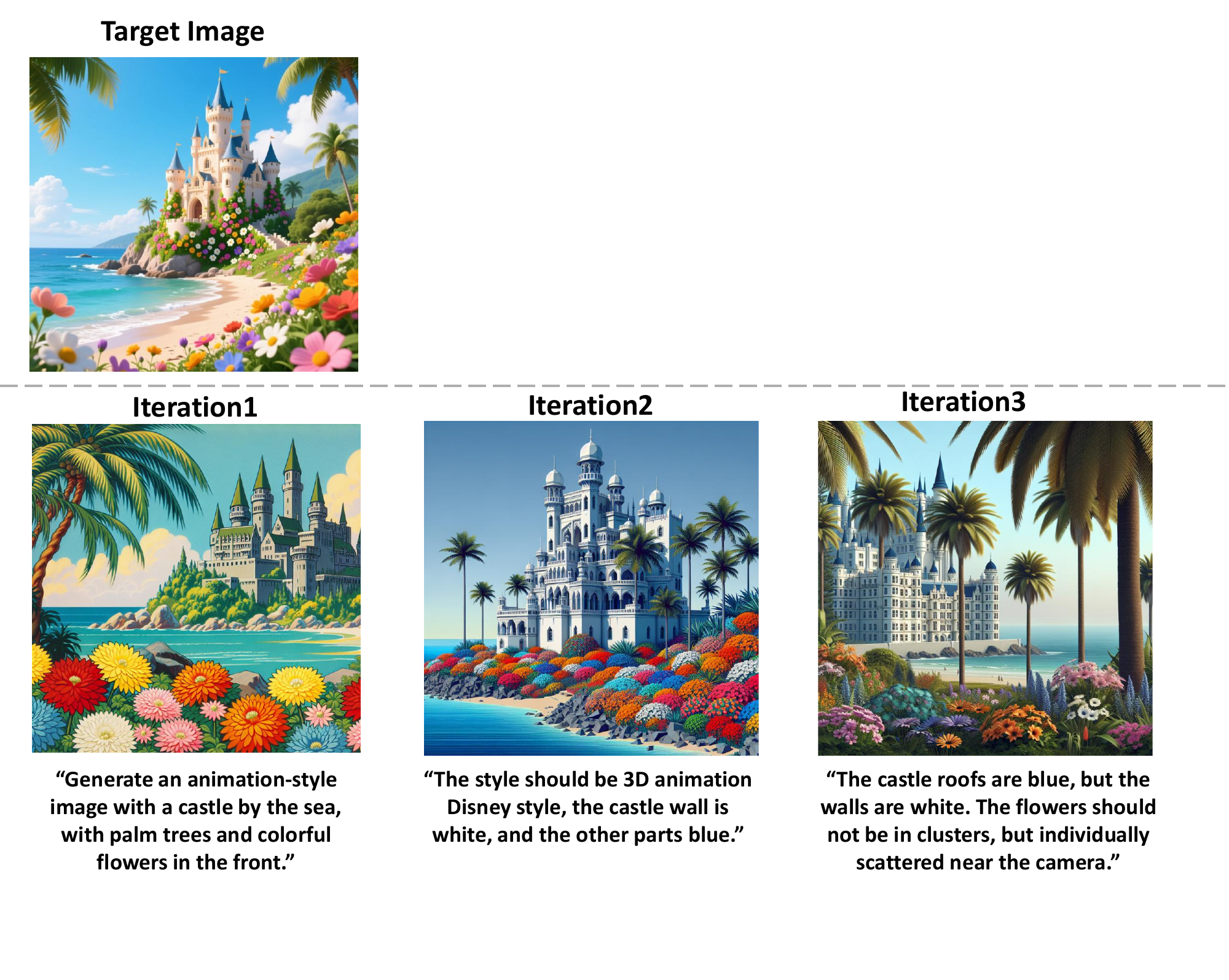}
  \caption{Generated images with their corresponding plain-text prompts across iterations for the third target.
    }
    \Description{A reference image of a seaside castle with palm trees and colorful flowers and three images generated using successive plain-text prompts. The prompts refine the animation style, castle colors, and flower arrangement. The generated images vary in architectural appearance, composition, and visual style.}
  \label{fig:3rd_text}
\end{figure*}

\textbf{The third target image:} \autoref{fig:3rd_got} presents the third target alongside the candidate images generated by \method across iterations, while \autoref{fig:3rd_text} shows the outputs from three iterations using plain-text prompts. 
The pattern is consistent with the previous cases: although the visual styles produced by \method in the first iteration differ noticeably from the target, they quickly converge toward it in the second and third iterations, both in style and composition. 
In contrast, plain-text prompting yielded outputs with somewhat aligned compositions, but the visual styles diverged more strongly, and important details, such as the appearance of the castle, failed to resemble the target.

\subsection{Summary of Image Generation Results} 
Across all three target images, the generated outcomes illustrate how \method can support iterative refinement in image generation.
The participant could preserve desired attributes while allowing the system to explore variations elsewhere.
These examples illustrate the applicability of the interaction mechanisms observed in our webpage study to image generation.
However, further controlled studies are needed to establish their effectiveness in this domain.

\clearpage

\section{Demonstration: \method for Video Generation} 
\label{appendix:video}

\begin{figure*}[h!]
  \centering
  \includegraphics[width=\linewidth]{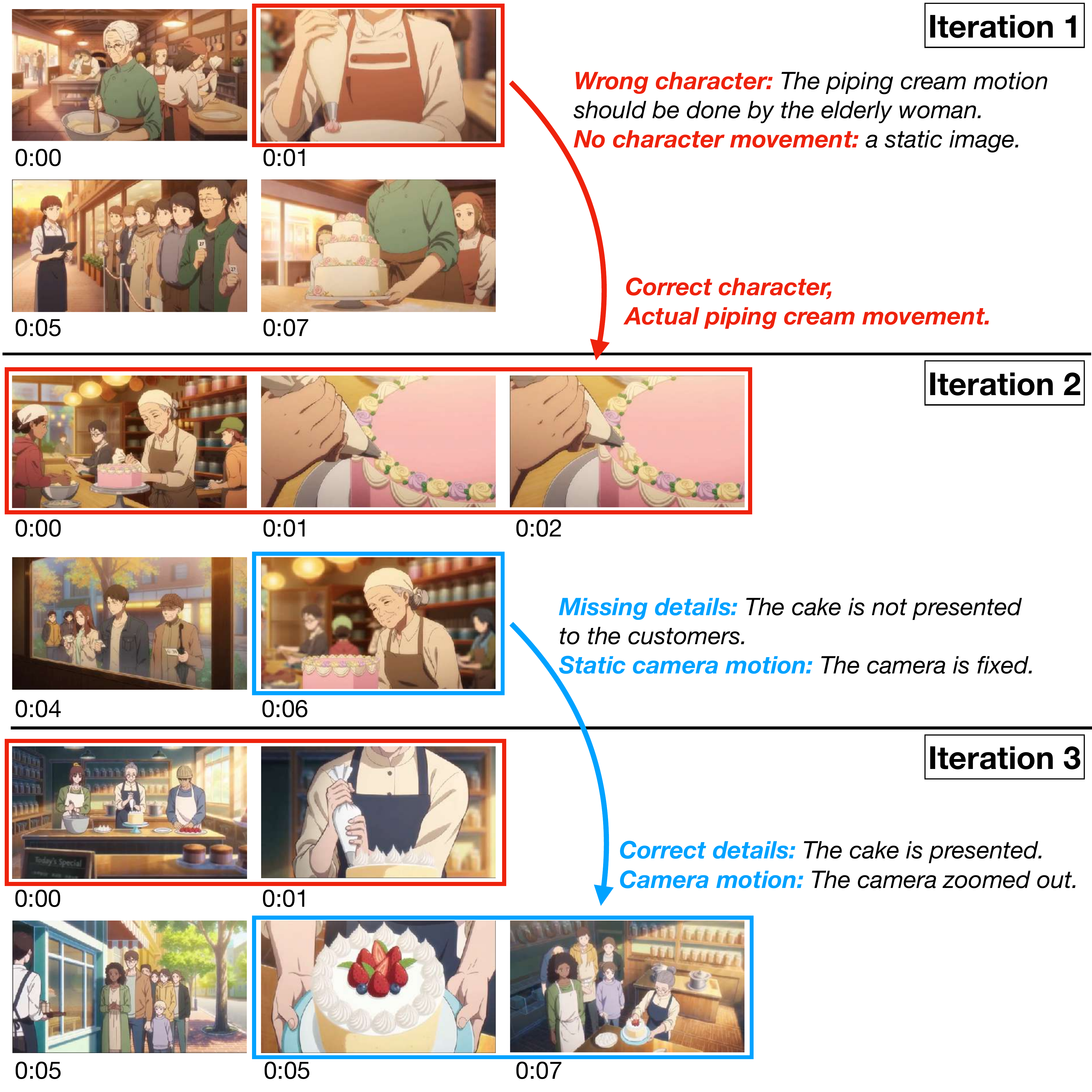}
  \caption{Iterative refinement of a video generated with \method. The system progressively corrects misaligned character actions, introduces realistic motion, and adds missing narrative elements (e.g., cake presentation), while improving camera movement across iterations.
}
\Description{Three sequences of timestamped video frames showing iterative refinement of a bakery scene. The first iteration depicts the wrong character performing the cake-decorating action. The second corrects the character and introduces piping motion. The third includes the presentation of the finished cake and a zooming-out camera movement. Colored annotations identify the issues and their subsequent corrections.}
  \label{fig:video-example}
\end{figure*}

Finally, we demonstrate how \method can be integrated into a video generation workflow. 
Key frames from an example video at each iteration are shown in \autoref{fig:video-example}. 
The target video follows this narrative: \textit{``an elderly woman, who is a master chef in a bakery, pipes cream onto a cake, a line of customers forms, and the finished cake is presented.''} 
The video is also expected to include both \textbf{realistic character motion} and \textbf{natural camera movement}.  

In the first iteration, several mis-alignments are observed. The cream-piping action is performed by the wrong character, and multiple frames remain static with no visible motion. 
As shown in \autoref{fig:video-example}, these issues are corrected in the second iteration: the elderly woman performs the piping, and the motion becomes explicit and continuous (the cream is actually being made). 
However, the cake is not presented to the customers at the end, and the camera angle remains static. 
In the third iteration, these remaining issues are resolved while preserving the correct details. The cake is clearly presented to the customers, and the scene is enhanced with smooth camera movement, zooming out from the cake to reveal the full bakery environment.

